\documentclass[aps,pra,reprint,amsmath,amssymb,superscriptaddress,longbibliography,floatfix]{revtex4-2}
\usepackage[T1]{fontenc}
\usepackage[utf8]{inputenc}
\usepackage{lmodern}
\usepackage{graphicx}
\usepackage{bm}
\usepackage[colorlinks=true,citecolor=blue,linkcolor=blue,urlcolor=blue]{hyperref}
\ifdefined\pdfglyphtounicode
  \InputIfFileExists{glyphtounicode-cmex.tex}{}{}
\fi
\begin{document}

\title{Slow Modes Need Not Slow a Near-Carnot Engine}
\author{Haojie Dong}
\affiliation{Department of Physics, Nanchang University, Nanchang 330031, China}
\author{Weiwei Zhang}
\affiliation{Department of Physics, Nanchang University, Nanchang 330031, China}
\author{Wu-Ming Liu}
\email{wmliu@iphy.ac.cn}
\affiliation{Beijing National Laboratory for Condensed Matter Physics, Institute of Physics, Chinese Academy of Sciences, Beijing 100190, China}
\author{Jianhui Wang}
\email{wangjianhui@ncu.edu.cn}
\affiliation{Department of Physics, Nanchang University, Nanchang 330031, China}
\date{\today}

\begin{abstract}
Quasistatic Carnot cycles require even the slowest driven mode to track
equilibrium. However, approaching Carnot efficiency requires only vanishing entropy
production per unit heat absorbed. In this paper, we show that many-body engines
can approach this limit on cycles asymptotically shorter than their longest driven
relaxation time. In the cyclic entropy balance, a slow mode's constant mean-force
contribution cancels between hot and cold contacts. Counterintuitively, as more
modes remain nearly frozen, heat intake stays extensive and entropy production per
degree of freedom vanishes. Periodic linear response links efficiency--power
scaling to the long-time decay of equilibrium force correlations. An exact
harmonic-chain solution yields a square-root law beyond linear response. For the
two-dimensional $XY$ model, infrared theory predicts a logarithmic correction,
while simulations show high efficiency with suppressed slow-mode response. A
tunable resistor--capacitor ladder could test the chain prediction. Our results
reveal how near-reversible energy conversion can emerge without global
equilibration, connecting collective nonequilibrium dynamics to the thermodynamic
performance of many-body systems.
\end{abstract}
\maketitle

\section{Introduction}
A larger working medium can deliver more work per cycle, yet its
longest-wavelength modes may also take longer to equilibrate. If a
near-Carnot engine must wait for these modes, the longer cycle can
offset the gain in power from the extra work. The
competition between faster cycling and irreversible losses underlies
studies of efficiency at maximum
power~\cite{CurzonAhlborn1975,VanDenBroeck2005,SchmiedlSeifert2008,EspositoLindenbergVanDenBroeck2009,EspositoEtAl2010,WangHeWu2012,ShengTu2015}.
These losses depend on how the engine is
driven~\cite{AbiusoPerarnauLlobet2020,ShenEtAl2026} and how its
working medium relaxes~\cite{RoySoodGanapathy2023,BrolloEtAl2025}.

A many-body engine has been realized with an ultracold
gas~\cite{KochEtAl2023}. Collective effects can enhance engine
performance~\cite{JaramilloEtAl2016,NiedenzuKurizki2018,LiangMa2025,ForaoEtAl2026},
and collective control can reduce finite-time
dissipation~\cite{RolandiEtAl2023}. Yet weakly damped long-wavelength
modes can take increasingly long to equilibrate~\cite{MakiZhou2024}.
In critical engines, for example, an enhanced equilibrium response
can increase the work per cycle, while slow thermalization limits
the cycle rate~\cite{CampisiFazio2016,LuoEtAl2024} and work
fluctuations affect the reliability of the
output~\cite{HolubecRyabov2017Fluctuations}. A quasistatic Carnot
cycle must allow even the slowest mode coupled to the drive to
equilibrate.

Approaching Carnot efficiency, however, requires only that the entropy
produced per unit heat absorbed vanish. Power--efficiency bounds
constrain the power attainable at a given
efficiency~\cite{ShiraishiSaitoTasaki2016,ShiraishiTajima2017,MaEtAl2018,EglintonBrandner2022}.
In steady-state engines, current fluctuations impose further constraints
on dissipation~\cite{GingrichEtAl2016,PietzonkaSeifert2018}.
For cyclic engines, the decay of dissipation with cycle time can enter
such bounds as an input~\cite{MaFu2025,Zhai2026}. Equilibrium force
correlations contain both the relaxation rates and the weights with
which modes couple to the drive~\cite{Kawasaki2002,BonancaDeffner2014,SivakCrooks2012}.
A single slow mode may carry little weight in the force correlation,
but the number of modes too slow to follow the drive can grow with
system size. Can the engine still approach Carnot efficiency on cycles
much shorter than its longest driven relaxation time while absorbing
an extensive amount of heat? If so, which relaxation modes determine
how the efficiency gap scales with power per degree of freedom?

In this paper, we show that a many-body heat engine can approach
Carnot efficiency on cycles asymptotically shorter than its longest
driven relaxation time, with extensive heat intake and work output.
The constant part of a slow mode's mean generalized force cancels
between the two thermal contacts. Periodic linear response relates
the resulting efficiency--power exponents to the long-time decay of
equilibrium force correlations. An exactly solvable harmonic chain
exhibits a square-root law at fixed driving amplitude beyond linear
response. For the interacting two-dimensional $XY$ model, infrared
theory predicts a logarithmic correction, while simulations show
high efficiency with suppressed lowest-mode response.

\section{Efficiency--power scaling}
We consider a many-body heat engine operating on a finite-time
Carnot-like cycle between baths at fixed temperatures $T_h>T_c>0$.
Its working medium has $N$ degrees of
freedom in $d$ dimensions and Hamiltonian $H(J)=JH_0$, where
$H_0$ is fixed and $J>0$ is controlled.
With $k_B=1$, the Gibbs reference is
$\pi_K=Z_N(K)^{-1}e^{-KH_0}$, where $K=J/T_{\mathrm{ref}}$
and $T_{\mathrm{ref}}$ equals the bath temperature during
each contact.

\begin{figure}[t]
\centering
\includegraphics{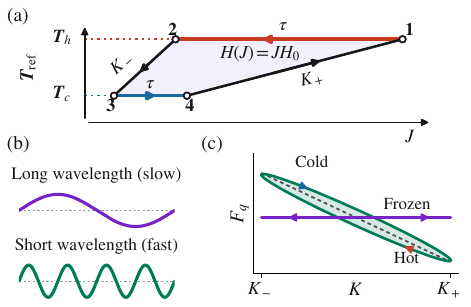}
\caption{Cycle protocol and the role of collective modes.
(a) Hot ($1\to2$) and cold ($3\to4$) contacts last $\tau$.
The isolated strokes preserve $K_\pm$, and $T_{\mathrm{ref}}$ labels the
instantaneous Gibbs reference.
(b) Schematic long- and short-wavelength mode shapes
over the same spatial interval. (c) Schematic mode contribution
$F_q$ to the mean force versus $K$. A frozen mode retraces a horizontal
line. A fast mode lags its Gibbs reference (dashed) and encloses a small
area $\oint F_q\,dK$, its contribution to the cycle entropy production.}
\label{fig:cycle}
\end{figure}

Fix $K_+>K_->0$; their difference sets the driving amplitude.
The hot contact drives $K_+\to K_-$ at $T_h$, followed by an
isolated rescaling $J:T_hK_-\to T_cK_-$ at fixed configuration.
The cold contact reverses the path at $T_c$, and a second isolated
rescaling closes the cycle [see Fig.~\ref{fig:cycle}(a)].
The isolated strokes exchange no heat and preserve both the actual
distribution and the Gibbs reference, paralleling uniform spectral
scaling in quantum Carnot cycles~\cite{XiaoGong2015}.
Each contact lasts $\tau$, and the isolated strokes have negligible duration.
The cycle-averaged power is $P=W_{\mathrm{out}}/(2\tau)$, where
$W_{\mathrm{out}}$ is the mean work output per cycle. We define the
normalized power per degree of freedom as $\bar p=2P/(w_0N)$, where
$w_0>0$ is the limiting reversible work per degree of freedom.

The drive couples to the generalized force $X_J=\partial_JH=H_0$.
At a fixed hot-bath equilibrium reference $K_0$, define
$C_X(t)=\langle\delta X_J(t)\delta X_J(0)\rangle$, with
$\delta X_J=X_J-\langle X_J\rangle$.
Let $\tau_{\mathrm{rel}}$ denote the longest relaxation time
among modes with nonzero overlap with $X_J$.
Contact times grow with $N$ while satisfying
$\tau\ll\tau_{\mathrm{rel}}$.
Suppose $C_X(t)/N\propto t^{-\kappa}$, with $\kappa>0$.
Using periodic linear response~\cite{BrandnerSaitoSeifert2015} to
leading order in the driving amplitude, we obtain the
efficiency--power law
\begin{equation}
 \Delta\eta=[B_\kappa+o(1)]\bar p^{\rho}
             [\ln(1/\bar p)]^{\ell},
 \label{eq:efficiency-power}
\end{equation}
where $\Delta\eta=\eta_C-\eta$, $\eta_C=1-T_c/T_h$, and
$\rho=\min\{\kappa,1\}$.
Here $\ell=1$ at $\kappa=1$ and $\ell=0$ otherwise.
The coefficient $B_\kappa>0$ depends on the driving protocol
and microscopic dynamics.

To derive Eq.~\eqref{eq:efficiency-power}, we relate the efficiency gap
to the entropy produced per cycle. We consider cycles with an extensive reversible entropy change,
$\Delta S_N=S_N(K_-)-S_N(K_+)=N\Delta s+o(N)$, where $\Delta s>0$.
The corresponding reversible work per degree of freedom is
$w_0=(T_h-T_c)\Delta s$.
In the periodic state, taking heat into the medium and work
delivered by it as positive, we have
$W_{\mathrm{out}}=Q_h+Q_c$ and
$\Sigma_{\mathrm{cyc}}=-Q_h/T_h-Q_c/T_c$
\cite{Sekimoto1998,Seifert2005,Seifert2012,DingLiuXing2022,EspositoVanDenBroeck2011}.
For $Q_h>0$, the efficiency $\eta=W_{\mathrm{out}}/Q_h$
therefore satisfies
$\Delta\eta=T_c\Sigma_{\mathrm{cyc}}/Q_h$.
If heat intake per degree of freedom has a finite positive limit,
Carnot efficiency is approached precisely when
$\Sigma_{\mathrm{cyc}}/N\to0$.

The entropy balance also gives
$\Sigma_{\rm cyc}=-\oint K\,d\langle X_J\rangle
=\oint\langle X_J\rangle\,dK$.
The force correlation $C_X(t)$ determines the linear
response~\cite{Kubo1957}; its time integral enters slow-driving
dissipation~\cite{SekimotoSasa1997,Kawasaki2002,BonancaDeffner2014,WatanabeXuMinami2026}
and thermodynamic
geometry~\cite{SalamonBerry1983,Crooks2007,SivakCrooks2012,RotskoffCrooks2015,RotskoffEtAl2017,ZulkowskiEtAl2012,BrandnerSaito2020,FrimDeWeese2022,LiIzumida2025,SawchukSivak2026}.
For $X_J=\int d^dr\,\mathcal O(\mathbf r)$, dynamic
scaling~\cite{HohenbergHalperin1977,Henkel1992} gives
$C_X(t)/N\sim t^{-\kappa}$ with
$\kappa=(2d_{\mathcal O}-d)/z$,
where $z>0$ is the dynamic exponent and $d_{\mathcal O}$ is the
scaling dimension of the leading local operator with nonzero
drive overlap.

To resolve dissipation by relaxation rate, we use periodic linear
response~\cite{BrandnerSaitoSeifert2015,ProesmansCleurenVanDenBroeck2016}
for detailed-balance dynamics with reference generators
$\mathcal L_{\alpha,0}=r_\alpha\mathcal L_0$ at $K=K_0$,
where $r_\alpha>0$ are fixed and independent of $N$.
Taking $\mathcal L_0=\mathcal L_{h,0}$ sets $r_h=1$.
In rescaled time $du=r_\alpha dt$, both contacts share this
generator and the period is $\mathcal T_r=(r_h+r_c)\tau$.
Write $K(u)=K_0+\epsilon G(u/\mathcal T_r)$ for a fixed smooth
unit-period profile $G$, and define the driven spectral measure by
$C_X(u)/N=\int_0^\infty e^{-\lambda u}d\mu_N(\lambda)$,
where $\lambda$ is a relaxation rate of $\mathcal L_0$.
The periodic first-order force lag then gives
\begin{equation}
 \frac{\Sigma_{\mathrm{cyc}}^{(2)}}{N}
 =\epsilon^2\int_0^\infty
 F_G(\lambda\mathcal T_r)\,d\mu_N(\lambda),
 \label{eq:periodic-spectrum}
\end{equation}
where the superscript denotes the quadratic contribution.
The positive protocol kernel satisfies $F_G(x)\propto x$ for
$x\ll1$ and $F_G(x)\propto x^{-1}$ for $x\gg1$.

Equation~\eqref{eq:periodic-spectrum} explains why slow modes
need not prevent near-reversible operation.
For $\lambda(q)\propto q^z$, where $q$ is the wave number and
$z>0$, the longer-wavelength mode sketched in
Fig.~\ref{fig:cycle}(b) relaxes more slowly.
When $\lambda\mathcal T_r\ll1$, a mode's contribution to the
mean force remains nearly constant throughout the cycle.
In the frozen limit, the hot and cold contacts trace the horizontal
line in Fig.~\ref{fig:cycle}(c) in opposite directions, so the
constant force contributes zero to the cycle integral.
For a nearly frozen mode, the remaining dissipative weight scales
as $F_G(\lambda\mathcal T_r)\propto\lambda\mathcal T_r$.

Equation~\eqref{eq:periodic-spectrum} sums the mode contributions
with the weights $d\mu_N(\lambda)$ from the equilibrium force
autocorrelation. The long-time tail $t^{-\kappa}$ is integrable
only for $\kappa>1$. At $\kappa=1$, each decade of relaxation
rates between $\mathcal T_r^{-1}$ and a fixed microscopic rate
contributes equally at leading order, giving a logarithmic correction.
Using $\mathcal T_r=(r_h+r_c)\tau$, we obtain
\begin{equation}
 \frac{\Sigma_{\rm cyc}}{N}
 =S_\kappa\,\tau^{-\rho}(\ln\tau)^\ell[1+o(1)]
   +O(\epsilon^3),
 \label{eq:entropy-scaling}
\end{equation}
where $S_\kappa>0$ is proportional to $\epsilon^2$.
We first expand in the driving amplitude at fixed $N$ and $\tau$.
The relative correction $o(1)$ vanishes in the subsequent joint
size--time limit of the quadratic term. Derivations of Eqs.~\eqref{eq:efficiency-power}--\eqref{eq:entropy-scaling}
are given in Sec.~I of the Supplemental Material (SM)~\cite{SM}.

For $\tau_{\rm rel}\propto N^{z/d}$, choose $\tau=N^a$
with $0<a<z/d$.
As the system grows,
$\tau/\tau_{\rm rel}\propto N^{a-z/d}\to0$.
Along this sequence, heat intake and work per degree of freedom
approach positive reversible limits to first order in the
driving amplitude.
Combining Eq.~\eqref{eq:entropy-scaling} with the exact gap
identity gives, to leading response order,
\[
 \Delta\eta=[B_\kappa+o(1)]N^{-a\rho}(a\ln N)^\ell
 \longrightarrow 0,
\]
where $B_\kappa=T_cS_\kappa/(T_h\Delta s)$.
Thus the leading efficiency gap vanishes while the slowest
driven modes remain nearly frozen.
At this order, $\bar p=\tau^{-1}[1+o(1)]$, so eliminating $\tau$
recovers Eq.~\eqref{eq:efficiency-power}.
For $a<1$, the total power $P=N^{1-a}[w_0/2+o(1)]$ grows
even as power per degree of freedom
vanishes~\cite{CampisiFazio2016,HolubecRyabov2017Power}.

Two working media illustrate how an engine can approach Carnot efficiency
even when its slowest driven modes do not track their instantaneous
equilibrium values. The harmonic chain permits an exact test of the
efficiency--power scaling law beyond linear response. Simulations of the
interacting $XY$ model measure the lowest-mode response and probe the
infrared prediction for dissipation.

\begin{figure}[t]
\centering
\includegraphics{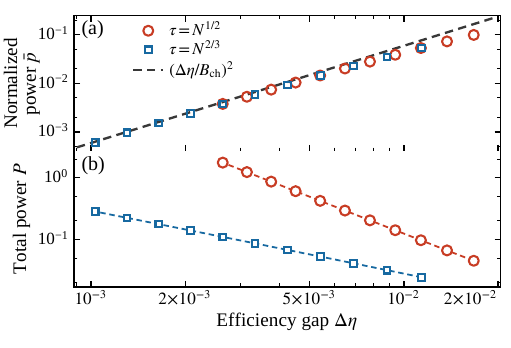}
\caption{Harmonic-chain power versus efficiency gap.
(a) Normalized power per degree of freedom $\bar p$.
The dashed line gives $\bar p=(\Delta\eta/B_{\mathrm{ch}})^2$.
(b) Total power $P$ on the same logarithmic efficiency-gap axis. Red circles denote
$\tau=N^{1/2}$ and blue squares $\tau=N^{2/3}$, with
$N=2^6,2^7,\ldots,2^{16}$ increasing from right to left.
Dashed lines in (b) connect successive sizes. Parameters are $(T_h,T_c)=(1,0.8)$,
$(K_-,K_+)=(1.3,1.5)$, and $\Gamma=1$.}
\label{fig:chain}
\end{figure}

\begin{figure}[t]
\centering
\includegraphics{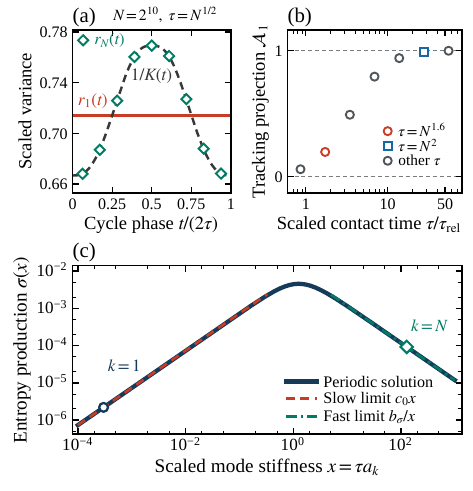}
\caption{Mode tracking and entropy production in the harmonic chain
of Fig.~\ref{fig:chain} at $N=2^{10}$.
(a) Slowest- and fastest-mode scaled variances $r_1(t)$ (solid line) and
$r_N(t)$ (open diamonds) for $\tau=N^{1/2}=32$, with Gibbs reference
$1/K(t)$ (dashed).
(b) Tracking projection $\mathcal A_1$ versus $\tau/\tau_{\rm rel}$.
From left to right, $\tau=N^a$ with
$a=1.5,1.6,1.7,1.8,1.9,2.0,2.1$.
The red circle marks $\tau=N^{1.6}$ and the blue square
$\tau=N^2$. Other times are shown in gray.
(c) Single-mode entropy production per cycle versus $x=\tau a_k$.
Dashed and dash-dotted lines give $c_0x$ (slow) and
$b_\sigma/x$ (fast), respectively.
The open circle and diamond mark the modes in (a) at
$x_1\simeq3.0\times10^{-4}$ and $x_N\simeq128$.}
\label{fig:chain-modes}
\end{figure}

\section{Exact harmonic-chain engine}
The harmonic chain has no finite-temperature phase transition.
For $N$ real displacements with fixed boundaries
$\varphi_0=\varphi_{N+1}=0$, consider
\begin{equation}
 H_{\mathrm{ch}}=\frac{J}{2}\sum_{i=0}^{N}
 (\varphi_{i+1}-\varphi_i)^2.
 \label{eq:chain-H}
\end{equation}
During contact with bath $\alpha$, local overdamped Langevin
dynamics is
$d\varphi_i=-\Gamma\partial_{\varphi_i}H_{\mathrm{ch}}dt
+\sqrt{2\Gamma T_\alpha}\,dW_i$, with fixed mobility
$\Gamma>0$ and independent Wiener increments. Sine modes $y_k$
diagonalize the Hamiltonian as
$H_{\mathrm{ch}}=(J/2)\sum_ka_ky_k^2$, with discrete Laplacian
eigenvalues $a_k=4\sin^2[\pi k/(2(N+1))]$.
The scaled variances $r_k=a_k\langle y_k^2\rangle$ obey
$\dot r_k=-2\Gamma Ja_k[r_k-1/K(t)]$.
All modes have the same equilibrium reference $1/K(t)$, with
$K(t)=J(t)/T_\alpha$. The hot and cold contacts use smooth, time-reversed driving
protocols $K(t)$, with $\dot K=0$ at the start and end of
each contact.

At the hot reference coupling $J_{\rm ref}=T_h(K_-+K_+)/2$,
the slowest variance relaxes on the timescale
$\tau_{\rm rel}=(2\Gamma J_{\rm ref}a_1)^{-1}\propto N^2$.
Since $a_k\simeq q_k^2$ for $q_k=\pi k/(N+1)\ll1$, the relaxation
time scales as $q_k^{-2}$ ($z=2$, $d=1$).
The exact equilibrium force correlation obeys
$C_X(t)/N\propto t^{-1/2}$ for $1\ll t\ll N^2$, corresponding to
$(\kappa,\rho,\ell)=(1/2,1/2,0)$.

For fixed $K_+>K_->0$ and contact times growing within
$1\ll\tau\ll N^2$, the exact periodic mode sum gives vanishing
entropy production per degree of freedom, while heat intake and
work per degree of freedom approach positive reversible limits.
The gap identity gives
\begin{equation}
 \Delta\eta=[B_{\mathrm{ch}}+o(1)]\tau^{-1/2}
 =[B_{\mathrm{ch}}+o(1)]\bar p^{1/2},
 \label{eq:chain-gap}
\end{equation}
where the periodic single-mode entropy integral determines
$B_{\mathrm{ch}}>0$. This exact square-root law establishes the
$\kappa=1/2$ branch of Eq.~\eqref{eq:efficiency-power} at fixed
driving amplitude beyond linear response. The slowest modes thus
remain nearly frozen as the chain approaches Carnot efficiency.

The sequences $\tau=N^{1/2}$ and $\tau=N^{2/3}$ approach the same
curve with the independently calculated prefactor
$B_{\mathrm{ch}}\simeq0.0411$ [Fig.~\ref{fig:chain}(a)].
In Fig.~\ref{fig:chain}(b), total power grows as
$P\propto(\Delta\eta)^{-2}$ and
$P\propto(\Delta\eta)^{-1}$, respectively.

At $N=2^{10}$ and $\tau=N^{1/2}=32$, $r_1$ remains nearly constant,
while $r_N$ closely follows $1/K(t)$, as shown in Fig.~\ref{fig:chain-modes}(a).
The tracking projection $\mathcal A_1$ is the least-squares slope of
$r_1(t)$ against $1/K(t)$, with both profiles centered over the cycle. A frozen mode gives $\mathcal A_1=0$, and exact tracking of the
equilibrium profile gives $\mathcal A_1=1$.
It rises from $0.057$ to $0.996$ for seven contact times
$\tau=N^a$ with $a=1.5,1.6,\ldots,2.1$ in Fig.~\ref{fig:chain-modes}(b).

Let $\sigma(x)$ denote the entropy produced by mode $k$ over one
complete cycle, with $x=\tau a_k$.
Since $\sigma(x)\sim c_0x$ for slow modes and
$\sigma(x)\sim b_\sigma/x$ for fast modes, dissipation per mode
peaks at intermediate relaxation times
[Fig.~\ref{fig:chain-modes}(c)]. At $\tau=32$, the slowest mode has
$x_1\simeq3.0\times10^{-4}$ and
$\sigma(x_1)\simeq2.2\times10^{-6}$.
Along $\tau=N^a$ with $0<a<1$, the number of modes with
$\tau a_k\lesssim1$ grows as $N^{1-a/2}$, while their fraction falls
as $N^{-a/2}$. Remarkably, dissipation per degree of freedom vanishes
even as the number of nontracking modes grows.

For a class of overdamped quadratic media, the exact periodic solution
likewise yields the exponents of Eq.~\eqref{eq:efficiency-power} at
fixed driving amplitude as $\tau$ grows with $N$ while
$\tau/\tau_{\rm rel}\to0$.
The definition of $\mathcal A_1$, the derivation of Eq.~\eqref{eq:chain-gap},
the extension to quadratic media, and the numerical procedures for
Figs.~\ref{fig:chain} and~\ref{fig:chain-modes} are given in Sec.~II
of the SM~\cite{SM}.

\section{Interacting \texorpdfstring{$XY$}{XY} medium}
Planar spins describe thin-film magnetic hysteresis~\cite{ZhaoLiu2002}. For the marginal branch, $N$ unit spins
$\mathbf s_i=(\cos\theta_i,\sin\theta_i)$ occupy a periodic
square lattice with $N^{1/2}$ sites per side and Hamiltonian
\begin{equation}
 H_{XY}=-J\sum_{\langle ij\rangle}\mathbf s_i\cdot\mathbf s_j.
 \label{eq:xy-H}
\end{equation}
\begin{figure}[t]
\centering
\includegraphics[width=\columnwidth]{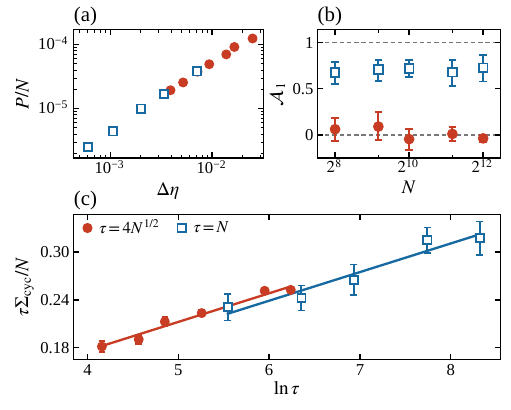}
\caption{Performance and lowest-mode response of the $XY$ engine.
Filled red circles denote $\tau=4N^{1/2}$ and open blue squares
$\tau=N$ in all three panels.
(a) Power per spin versus efficiency gap.
(b) Lowest-mode tracking projection $\mathcal A_1$ versus the number
of spins $N$ for both protocols at $N=2^8,9\cdot 2^6,2^{10},9\cdot 2^8,2^{12}$. Dashed lines mark zero and unit projection.
(c) Scaled entropy production $\tau\Sigma_{\rm cyc}/N$ versus
$\ln\tau$. The lines show a joint fit with a common slope and
separate intercepts. Error bars show conservative standard-error estimates in (a)
and (c). In (b), they show approximate pointwise $95\%$ intervals
that include uncertainty in the equilibrium reference.}
\label{fig:xy-response}
\end{figure}

For $K_+>K_->K_{\mathrm{BKT}}$, the low-temperature
Berezinskii--Kosterlitz--Thouless (BKT) phase~\cite{Berezinskii1971,KosterlitzThouless1973}
has zero spontaneous magnetization~\cite{MerminWagner1966},
finite stiffness and bound vortices~\cite{NelsonKosterlitz1977,Minnhagen1987}.
Stiffness also governs vortex binding in two-dimensional
Bose~\cite{PoZhou2015,SuBrand2017} and Fermi gases~\cite{XuZhang2015,MulkerinEtAl2017}.
The long-wavelength $XY$ theory is a compact massless Gaussian
field~\cite{Kosterlitz1974,JoseEtAl1977}, with renormalized helicity
modulus $\Upsilon$~\cite{FisherBarberJasnow1973} and Hamiltonian
$H_{\mathrm{IR}}=(\Upsilon/2)\sum_{\mathbf q\ne0}
\hat q^2|\phi_{\mathbf q}|^2$.
Here $\phi_{\mathbf q}$ is the coarse-grained phase amplitude and
$\hat q^2\sim q^2$ the lattice Laplacian eigenvalue.
The microscopic force projects onto the stiffness density
$\mathcal O\propto(\nabla\phi)^2$, with
$d_{\mathcal O}=2$~\cite{JoseEtAl1977}.
Its integrable connected spatial correlations give an extensive
reversible entropy change.
Local Metropolis dynamics~\cite{MetropolisEtAl1953} has a
relaxational model-A spin-wave
sector~\cite{HohenbergHalperin1977,HalperinHohenbergMa1974},
with $\tau_q\propto(D\hat q^2)^{-1}$ and finite diffusion coefficient
$D>0$, giving $z=2$. Since $q_{\min}=2\pi/N^{1/2}$ in $d=2$,
the lowest spin-wave mode has a relaxation time of order $N/D$.
This spin-wave sector yields
$(\kappa,\rho,\ell)=(1,1,1)$.

For contacts long compared with local relaxation times and short
compared with this spin-wave relaxation time, the Gaussian infrared calculation
with smooth schedules and vanishing endpoint driving rates gives
$\Sigma_{\mathrm{cyc}}/N=[(\beta_hC_h+\beta_cC_c)/2+o(1)]
(\ln\tau)/\tau$, with heat intake approaching its positive
reversible value per spin.
Here $\beta_\alpha=T_\alpha^{-1}$ and
$C_h,C_c>0$ depend on the fixed protocol and microscopic
dynamics. Using the exact gap identity then yields
\begin{equation}
 \Delta\eta=[B_{XY}+o(1)]\frac{\ln\tau}{\tau}
 =[B_{XY}+o(1)]\bar p\ln(1/\bar p),
 \label{eq:xy-gap}
\end{equation}
where $B_{XY}=T_c(\beta_hC_h+\beta_cC_c)/(2T_h\Delta s)$
(SM Sec.~III \cite{SM}).
The logarithm comes from the broad range of responding wavelengths
in this $\kappa=1$ branch of Eq.~\eqref{eq:efficiency-power}. The nearly frozen
sector contributes $O(\tau^{-1})$ to the work loss and entropy
production per degree of freedom.

We simulate local single-spin Metropolis dynamics at
$(T_h,T_c)=(1,0.8)$ and $(K_-,K_+)=(1.3,1.5)$, above
$K_{\mathrm{BKT}}\simeq1.12$~\cite{Hasenbusch2005}.
We estimate the slowest spin-wave relaxation time $\tau_{\rm rel}$ from
the equilibrium autocorrelation of the lowest-mode power at $K=1.4$.
Its approximately diffusive scaling motivates the comparison
between $\tau=4N^{1/2}$ and $\tau=N$.
Both sequences show decreasing efficiency gap and power per spin
[Fig.~\ref{fig:xy-response}(a)]. Total power grows approximately as
$N^{1/2}$ for $\tau=4N^{1/2}$ and remains approximately constant for $\tau=N$.

As $N$ increases from $2^8$ to $2^{12}$ along $\tau=4N^{1/2}$,
$\eta/\eta_C$ rises from $0.875$ to $0.964$ even as
$\tau/\tau_{\rm rel}$ falls from $1.76$ to $0.40$
(Sec.~IV of the SM~\cite{SM}).
Across all five sizes, the projection $\mathcal A_1$ of the mean
lowest-mode power onto its Gaussian equilibrium reference remains
consistent with zero [Fig.~\ref{fig:xy-response}(b)].
For $\tau=N$ over the same sizes, $\mathcal A_1$ stays near $0.7$
while $\eta/\eta_C$ rises from $0.964$ to $0.997$.
Over the simulated range, $\tau\Sigma_{\rm cyc}/N$ increases with
$\ln\tau$ [Fig.~\ref{fig:xy-response}(c)], consistent with the
predicted logarithmic correction.

\section{Proposed experimental test}
A resistor--capacitor ladder could test performance and mode response
together. Consider $N+1$ identical tunable grounded capacitors
$C_e(t)$ linked by $N$ nearest-neighbor
resistors $R_e$. At zero total charge, write the node charges as
$e_j=e_*(\varphi_{j+1}-\varphi_j)$, with fixed charge scale $e_*$.
The stochastic circuit~\cite{FreitasDelvenneEsposito2020} realizes
Eq.~\eqref{eq:chain-H}, with $J=e_*^2/C_e$ and $\Gamma=1/(R_ee_*^2)$.
Johnson--Nyquist noise~\cite{Nyquist1928} supplies the local
thermal forcing. Synchronous capacitance modulation and switching
between equal-resistance banks held at the two bath temperatures implement the
contacts. Disconnecting the links preserves node charges during
the isolated rescalings.

For $N=2^5$, $R_e=10\,\mathrm{M\Omega}$ and
$C_e=420\,\mathrm{pF}$, comparable to those used in thermal-noise circuit
experiments~\cite{CilibertoEtAl2013}, give ideal mode-variance relaxation
times from $0.53\,\mathrm{ms}$ to $0.23\,\mathrm{s}$.
Contacts of $10$--$20\,\mathrm{ms}$ lie between them. Voltage and
capacitance records determine mode variances, work, and heat, testing
Eq.~\eqref{eq:chain-gap} and slow-mode nontracking. The circuit mapping
and heat and work expressions are derived in Sec.~V of the SM \cite{SM}.

\section{Conclusions}
We have shown that a many-body heat engine can
approach Carnot efficiency on cycles asymptotically shorter than its
longest driven relaxation time. In the cyclic entropy balance, the
constant part of a nearly frozen mode's mean generalized force
cancels between the hot and cold contacts. Even as the number of such
modes grows, entropy production per unit heat absorbed can vanish
while heat intake and work output remain extensive.

In periodic linear response, we find that the long-time decay of
equilibrium force correlations determines the efficiency--power
exponents independently of the size--time sequence within the scaling
window. In the harmonic chain, modes that relax on the cycle
timescale govern the square-root law even at finite driving amplitude.
For the two-dimensional $XY$ model, infrared theory predicts a
logarithmically corrected linear law, while our simulations show
high efficiency with suppressed lowest-mode response. 
A collective mode can set the equilibration time of an open
many-body system while contributing little to entropy production
over an engine cycle. More broadly, equilibrium force fluctuations
can reveal which collective relaxation processes govern dissipation
during energy conversion, even on cycles too short for global
equilibration.

\begin{acknowledgments}
We thank Prof.~Yongli Ma for his valuable comments on the manuscript.
This work was supported by the National Natural Science Foundation of China (Grant Nos. 12465009, 12334012, 12234012, and 52327808), the Major Program of the Jiangxi Provincial Natural Science Foundation (Grant No. 20224ACB201007), the National Key Research and Development Program of China (Grant Nos. 2021YFA0718300, 2021YFA1400900, and 2024YFF0726700), the Space Application System of China Manned Space Program, and the Elite Revitalizing Inner Mongolia Program (Grant No. 2025TGL05).

\end{acknowledgments}

\makeatletter
\let\auto@bib@innerbib\@empty
\makeatother


\begin{thebibliography}{99}
\bibitem{CurzonAhlborn1975}
F. L. Curzon and B. Ahlborn, Efficiency of a Carnot engine at maximum power output, \href{https://doi.org/10.1119/1.10023}{Am. J. Phys. \textbf{43}, 22 (1975)}.
\bibitem{VanDenBroeck2005}
C. Van den Broeck, Thermodynamic efficiency at maximum power, \href{https://doi.org/10.1103/PhysRevLett.95.190602}{Phys. Rev. Lett. \textbf{95}, 190602 (2005)}.
\bibitem{SchmiedlSeifert2008}
T. Schmiedl and U. Seifert, Efficiency at maximum power: An analytically solvable model for stochastic heat engines, \href{https://doi.org/10.1209/0295-5075/81/20003}{EPL \textbf{81}, 20003 (2008)}.
\bibitem{EspositoLindenbergVanDenBroeck2009}
M. Esposito, K. Lindenberg, and C. Van den Broeck, Universality of efficiency at maximum power, \href{https://doi.org/10.1103/physrevlett.102.130602}{Phys. Rev. Lett. \textbf{102}, 130602 (2009)}.
\bibitem{EspositoEtAl2010}
M. Esposito, R. Kawai, K. Lindenberg, and C. Van den Broeck, Efficiency at maximum power of low-dissipation Carnot engines, \href{https://doi.org/10.1103/PhysRevLett.105.150603}{Phys. Rev. Lett. \textbf{105}, 150603 (2010)}.
\bibitem{WangHeWu2012}
J. Wang, J. He, and Z. Wu, Efficiency at maximum power output of quantum heat engines under finite-time operation, \href{https://doi.org/10.1103/PhysRevE.85.031145}{Phys. Rev. E \textbf{85}, 031145 (2012)}.
\bibitem{ShengTu2015}
S. Sheng and Z. C. Tu, Constitutive relation for nonlinear response and universality of efficiency at maximum power for tight-coupling heat engines, \href{https://doi.org/10.1103/physreve.91.022136}{Phys. Rev. E \textbf{91}, 022136 (2015)}.
\bibitem{AbiusoPerarnauLlobet2020}
P. Abiuso and M. Perarnau-Llobet, Optimal cycles for low-dissipation heat engines, \href{https://doi.org/10.1103/PhysRevLett.124.110606}{Phys. Rev. Lett. \textbf{124}, 110606 (2020)}.
\bibitem{ShenEtAl2026}
Y. Shen, Z. Jiang, Y. Huang, B. M. Cleary, Y. Jiang, G. M. Rotskoff, and A. M. Lindenberg, Quantifying and minimizing dissipation in a nonequilibrium phase transition, \href{https://doi.org/10.1103/z9nd-rprp}{Phys. Rev. Lett. \textbf{137}, 078101 (2026)}.
\bibitem{RoySoodGanapathy2023}
N. Roy, A. K. Sood, and R. Ganapathy, Harnessing viscoelasticity to suppress irreversibility buildup in a colloidal Stirling engine, \href{https://doi.org/10.1103/PhysRevLett.131.238201}{Phys. Rev. Lett. \textbf{131}, 238201 (2023)}.
\bibitem{BrolloEtAl2025}
A. Brollo, A. del Campo, and A. Bastianello, Universal efficiency boost in prethermal quantum heat engines at negative temperature, \href{https://doi.org/10.1038/s41467-025-66424-1}{Nat. Commun. \textbf{16}, 10593 (2025)}.
\bibitem{KochEtAl2023}
J. Koch, K. Menon, E. Cuestas, S. Barbosa, E. Lutz, T. Fogarty, T. Busch, and A. Widera, A quantum engine in the BEC--BCS crossover, \href{https://doi.org/10.1038/s41586-023-06469-8}{Nature \textbf{621}, 723 (2023)}.
\bibitem{JaramilloEtAl2016}
J. Jaramillo, M. Beau, and A. del Campo, Quantum supremacy of many-particle thermal machines, \href{https://doi.org/10.1088/1367-2630/18/7/075019}{New J. Phys. \textbf{18}, 075019 (2016)}.
\bibitem{NiedenzuKurizki2018}
W. Niedenzu and G. Kurizki, Cooperative many-body enhancement of quantum thermal machine power, \href{https://doi.org/10.1088/1367-2630/aaed55}{New J. Phys. \textbf{20}, 113038 (2018)}.
\bibitem{LiangMa2025}
S. Liang, Y.-H. Ma, D. M. Busiello, and P. De Los Rios, Minimal model for Carnot efficiency at maximum power, \href{https://doi.org/10.1103/PhysRevLett.134.027101}{Phys. Rev. Lett. \textbf{134}, 027101 (2025)}.
\bibitem{ForaoEtAl2026}
G. A. L. For\~ao, A. Datta, C. E. Fiore, and A. C. Barato, Cyclic heat engine with the Ising model: Role of interactions and criticality, \href{https://doi.org/10.1088/1742-5468/ae8ce8}{J. Stat. Mech. \textbf{2026}, 083205 (2026)}.
\bibitem{RolandiEtAl2023}
A. Rolandi, P. Abiuso, and M. Perarnau-Llobet, Collective advantages in finite-time thermodynamics, \href{https://doi.org/10.1103/PhysRevLett.131.210401}{Phys. Rev. Lett. \textbf{131}, 210401 (2023)}.
\bibitem{MakiZhou2024}
J. Maki and F. Zhou, Emergent infrared conformal dynamics: Applications to strongly interacting quantum states, \href{https://doi.org/10.1103/PhysRevA.109.L051303}{Phys. Rev. A \textbf{109}, L051303 (2024)}.
\bibitem{CampisiFazio2016}
M. Campisi and R. Fazio, The power of a critical heat engine, \href{https://doi.org/10.1038/ncomms11895}{Nat. Commun. \textbf{7}, 11895 (2016)}.
\bibitem{LuoEtAl2024}
S. Luo, X. He, S. Guo, Y. Ma, J. He, and J. Wang, Critical quantum heat engines based on a homogeneous weakly interacting Bose gas, \href{https://doi.org/10.1103/PhysRevA.110.062612}{Phys. Rev. A \textbf{110}, 062612 (2024)}.
\bibitem{HolubecRyabov2017Fluctuations}
V. Holubec and A. Ryabov, Work and power fluctuations in a critical heat engine, \href{https://doi.org/10.1103/PhysRevE.96.030102}{Phys. Rev. E \textbf{96}, 030102(R) (2017)}.
\bibitem{ShiraishiSaitoTasaki2016}
N. Shiraishi, K. Saito, and H. Tasaki, Universal trade-off relation between power and efficiency for heat engines, \href{https://doi.org/10.1103/PhysRevLett.117.190601}{Phys. Rev. Lett. \textbf{117}, 190601 (2016)}.
\bibitem{ShiraishiTajima2017}
N. Shiraishi and H. Tajima, Efficiency versus speed in quantum heat engines: Rigorous constraint from Lieb--Robinson bound, \href{https://doi.org/10.1103/PhysRevE.96.022138}{Phys. Rev. E \textbf{96}, 022138 (2017)}.
\bibitem{MaEtAl2018}
Y.-H. Ma, D. Xu, H. Dong, and C.-P. Sun, Universal constraint for efficiency and power of a low-dissipation heat engine, \href{https://doi.org/10.1103/PhysRevE.98.042112}{Phys. Rev. E \textbf{98}, 042112 (2018)}.
\bibitem{EglintonBrandner2022}
J. Eglinton and K. Brandner, Geometric bounds on the power of adiabatic thermal machines, \href{https://doi.org/10.1103/PhysRevE.105.L052102}{Phys. Rev. E \textbf{105}, L052102 (2022)}.
\bibitem{GingrichEtAl2016}
T. R. Gingrich, J. M. Horowitz, N. Perunov, and J. L. England, Dissipation bounds all steady-state current fluctuations, \href{https://doi.org/10.1103/PhysRevLett.116.120601}{Phys. Rev. Lett. \textbf{116}, 120601 (2016)}.
\bibitem{PietzonkaSeifert2018}
P. Pietzonka and U. Seifert, Universal trade-off between power, efficiency, and constancy in steady-state heat engines, \href{https://doi.org/10.1103/PhysRevLett.120.190602}{Phys. Rev. Lett. \textbf{120}, 190602 (2018)}.
\bibitem{MaFu2025}
Y.-H. Ma and C. Fu, Unified approach to power-efficiency trade-off relations of generic thermal machines, \href{https://doi.org/10.1103/bvlw-rvvv}{Phys. Rev. E \textbf{112}, 054130 (2025)}.
\bibitem{Zhai2026}
R. X. Zhai, Geometric formulation of power-efficiency bounds in Carnot-like engines, \href{https://arxiv.org/abs/2605.02732}{arXiv:2605.02732} (2026).
\bibitem{Kawasaki2002}
M. Kawasaki, Out-of-equilibrium thermodynamic relations in systems with aging and slow relaxation, \href{https://doi.org/10.1103/PhysRevE.65.046145}{Phys. Rev. E \textbf{65}, 046145 (2002)}.
\bibitem{BonancaDeffner2014}
M. V. S. Bonan\c{c}a and S. Deffner, Optimal driving of isothermal processes close to equilibrium, \href{https://doi.org/10.1063/1.4885277}{J. Chem. Phys. \textbf{140}, 244119 (2014)}.
\bibitem{SivakCrooks2012}
D. A. Sivak and G. E. Crooks, Thermodynamic metrics and optimal paths, \href{https://doi.org/10.1103/PhysRevLett.108.190602}{Phys. Rev. Lett. \textbf{108}, 190602 (2012)}.
\bibitem{XiaoGong2015}
G. Xiao and J. Gong, Construction and optimization of a quantum analog of the Carnot cycle, \href{https://doi.org/10.1103/PhysRevE.92.012118}{Phys. Rev. E \textbf{92}, 012118 (2015)}.
\bibitem{BrandnerSaitoSeifert2015}
K. Brandner, K. Saito, and U. Seifert, Thermodynamics of micro- and nano-systems driven by periodic temperature variations, \href{https://doi.org/10.1103/PhysRevX.5.031019}{Phys. Rev. X \textbf{5}, 031019 (2015)}.
\bibitem{Sekimoto1998}
K. Sekimoto, Langevin equation and thermodynamics, \href{https://doi.org/10.1143/PTPS.130.17}{Prog. Theor. Phys. Suppl. \textbf{130}, 17 (1998)}.
\bibitem{Seifert2005}
U. Seifert, Entropy production along a stochastic trajectory and an integral fluctuation theorem, \href{https://doi.org/10.1103/physrevlett.95.040602}{Phys. Rev. Lett. \textbf{95}, 040602 (2005)}.
\bibitem{Seifert2012}
U. Seifert, Stochastic thermodynamics, fluctuation theorems and molecular machines, \href{https://doi.org/10.1088/0034-4885/75/12/126001}{Rep. Prog. Phys. \textbf{75}, 126001 (2012)}.
\bibitem{DingLiuXing2022}
M. Ding, F. Liu, and X. Xing, Unified theory of thermodynamics and stochastic thermodynamics for nonlinear Langevin systems driven by non-conservative forces, \href{https://doi.org/10.1103/PhysRevResearch.4.043125}{Phys. Rev. Research \textbf{4}, 043125 (2022)}.
\bibitem{EspositoVanDenBroeck2011}
M. Esposito and C. Van den Broeck, Second law and Landauer principle far from equilibrium, \href{https://doi.org/10.1209/0295-5075/95/40004}{EPL \textbf{95}, 40004 (2011)}.
\bibitem{Kubo1957}
R. Kubo, Statistical-mechanical theory of irreversible processes. I. General theory and simple applications to magnetic and conduction problems, \href{https://doi.org/10.1143/jpsj.12.570}{J. Phys. Soc. Jpn. \textbf{12}, 570 (1957)}.
\bibitem{SekimotoSasa1997}
K. Sekimoto and S.-i. Sasa, Complementarity relation for irreversible process derived from stochastic energetics, \href{https://doi.org/10.1143/jpsj.66.3326}{J. Phys. Soc. Jpn. \textbf{66}, 3326 (1997)}.
\bibitem{WatanabeXuMinami2026}
G. Watanabe, G.-H. Xu, and Y. Minami, Unified geometric formalism for dissipation and its fluctuations in finite-time microscopic heat engines, \href{https://doi.org/10.1103/wsl6-bjb7}{Phys. Rev. Research \textbf{8}, 043037 (2026)}.
\bibitem{SalamonBerry1983}
P. Salamon and R. S. Berry, Thermodynamic length and dissipated availability, \href{https://doi.org/10.1103/PhysRevLett.51.1127}{Phys. Rev. Lett. \textbf{51}, 1127 (1983)}.
\bibitem{Crooks2007}
G. E. Crooks, Measuring thermodynamic length, \href{https://doi.org/10.1103/PhysRevLett.99.100602}{Phys. Rev. Lett. \textbf{99}, 100602 (2007)}.
\bibitem{RotskoffCrooks2015}
G. M. Rotskoff and G. E. Crooks, Optimal control in nonequilibrium systems: Dynamic Riemannian geometry of the Ising model, \href{https://doi.org/10.1103/PhysRevE.92.060102}{Phys. Rev. E \textbf{92}, 060102(R) (2015)}.
\bibitem{RotskoffEtAl2017}
G. M. Rotskoff, G. E. Crooks, and E. Vanden-Eijnden, Geometric approach to optimal nonequilibrium control: Minimizing dissipation in nanomagnetic spin systems, \href{https://doi.org/10.1103/physreve.95.012148}{Phys. Rev. E \textbf{95}, 012148 (2017)}.
\bibitem{ZulkowskiEtAl2012}
P. R. Zulkowski, D. A. Sivak, G. E. Crooks, and M. R. DeWeese, Geometry of thermodynamic control, \href{https://doi.org/10.1103/PhysRevE.86.041148}{Phys. Rev. E \textbf{86}, 041148 (2012)}.
\bibitem{BrandnerSaito2020}
K. Brandner and K. Saito, Thermodynamic geometry of microscopic heat engines, \href{https://doi.org/10.1103/PhysRevLett.124.040602}{Phys. Rev. Lett. \textbf{124}, 040602 (2020)}.
\bibitem{FrimDeWeese2022}
A. G. Frim and M. R. DeWeese, Optimal finite-time Brownian Carnot engine, \href{https://doi.org/10.1103/PhysRevE.105.L052103}{Phys. Rev. E \textbf{105}, L052103 (2022)}.
\bibitem{LiIzumida2025}
Z. Li and Y. Izumida, Decomposition of metric tensor in thermodynamic geometry in terms of relaxation timescales, \href{https://doi.org/10.1103/PhysRevE.111.034113}{Phys. Rev. E \textbf{111}, 034113 (2025)}.
\bibitem{SawchukSivak2026}
J. R. Sawchuk and D. A. Sivak, Global thermodynamic manifold for conservative control of stochastic systems, \href{https://doi.org/10.1103/j59j-q88v}{Phys. Rev. Research \textbf{8}, 013004 (2026)}.
\bibitem{HohenbergHalperin1977}
P. C. Hohenberg and B. I. Halperin, Theory of dynamic critical phenomena, \href{https://doi.org/10.1103/RevModPhys.49.435}{Rev. Mod. Phys. \textbf{49}, 435 (1977)}.
\bibitem{Henkel1992}
M. Henkel, On the two-point correlation function in dynamical scaling and Schr\"odinger invariance, \href{https://doi.org/10.1142/S012918319200066X}{Int. J. Mod. Phys. C \textbf{3}, 1011 (1992)}.
\bibitem{ProesmansCleurenVanDenBroeck2016}
K. Proesmans, B. Cleuren, and C. Van den Broeck, Linear stochastic thermodynamics for periodically driven systems, \href{https://doi.org/10.1088/1742-5468/2016/02/023202}{J. Stat. Mech. \textbf{2016}, 023202 (2016)}.
\bibitem{SM}
See Supplemental Material for
the periodic-response derivation, the finite-amplitude solution for
quadratic media including the harmonic chain, the infrared calculation for the $XY$ medium, the numerical
methods, and the circuit mapping. It includes Refs.~\cite{HohenbergHalperin1977,Henkel1992,SawchukSivak2026,Kubo1957,BonancaDeffner2014,EspositoVanDenBroeck2011,VaikuntanathanJarzynski2009,BrandnerSaitoSeifert2015,ProesmansCleurenVanDenBroeck2016,Seifert2005,Seifert2012,DingLiuXing2022,Nyquist1928,FreitasDelvenneEsposito2020,CilibertoEtAl2013,Kosterlitz1974,JoseEtAl1977,MetropolisEtAl1953,Wolff1989,Kunsch1989,Hasenbusch2005}.
\bibitem{HolubecRyabov2017Power}
V. Holubec and A. Ryabov, Diverging, but negligible power at Carnot efficiency: Theory and experiment, \href{https://doi.org/10.1103/PhysRevE.96.062107}{Phys. Rev. E \textbf{96}, 062107 (2017)}.
\bibitem{ZhaoLiu2002}
D. Zhao, F. Liu, D. L. Huber, and M. G. Lagally, Step-induced magnetic-hysteresis anisotropy in ferromagnetic thin films, \href{https://doi.org/10.1063/1.1433179}{J. Appl. Phys. \textbf{91}, 3150 (2002)}.
\bibitem{Berezinskii1971}
V. L. Berezinskii, Destruction of long-range order in one-dimensional and two-dimensional systems having a continuous symmetry group. I. Classical systems, \href{https://www.jetp.ras.ru/cgi-bin/dn/e_032_03_0493.pdf}{Sov. Phys. JETP \textbf{32}, 493 (1971)}.
\bibitem{KosterlitzThouless1973}
J. M. Kosterlitz and D. J. Thouless, Ordering, metastability and phase transitions in two-dimensional systems, \href{https://doi.org/10.1088/0022-3719/6/7/010}{J. Phys. C \textbf{6}, 1181 (1973)}.
\bibitem{MerminWagner1966}
N. D. Mermin and H. Wagner, Absence of ferromagnetism or antiferromagnetism in one- or two-dimensional isotropic Heisenberg models, \href{https://doi.org/10.1103/physrevlett.17.1133}{Phys. Rev. Lett. \textbf{17}, 1133 (1966)}.
\bibitem{NelsonKosterlitz1977}
D. R. Nelson and J. M. Kosterlitz, Universal jump in the superfluid density of two-dimensional superfluids, \href{https://doi.org/10.1103/PhysRevLett.39.1201}{Phys. Rev. Lett. \textbf{39}, 1201 (1977)}.
\bibitem{Minnhagen1987}
P. Minnhagen, The two-dimensional Coulomb gas, vortex unbinding, and superfluid-superconducting films, \href{https://doi.org/10.1103/RevModPhys.59.1001}{Rev. Mod. Phys. \textbf{59}, 1001 (1987)}.
\bibitem{PoZhou2015}
H. C. Po and Q. Zhou, A two-dimensional algebraic quantum liquid produced by an atomic simulator of the quantum Lifshitz model, \href{https://doi.org/10.1038/ncomms9012}{Nat. Commun. \textbf{6}, 8012 (2015)}.
\bibitem{SuBrand2017}
S.-W. Su, I.-K. Liu, S.-C. Gou, R. Liao, O. Fialko, and J. Brand, Hidden long-range order in a spin-orbit-coupled two-dimensional Bose gas, \href{https://doi.org/10.1103/PhysRevA.95.053629}{Phys. Rev. A \textbf{95}, 053629 (2017)}.
\bibitem{XuZhang2015}
Y. Xu and C. Zhang, Berezinskii-Kosterlitz-Thouless phase transition in 2D spin-orbit-coupled Fulde-Ferrell superfluids, \href{https://doi.org/10.1103/PhysRevLett.114.110401}{Phys. Rev. Lett. \textbf{114}, 110401 (2015)}.
\bibitem{MulkerinEtAl2017}
B. C. Mulkerin, L. He, P. Dyke, C. J. Vale, X.-J. Liu, and H. Hu, Superfluid density and critical velocity near the Berezinskii-Kosterlitz-Thouless transition in a two-dimensional strongly interacting Fermi gas, \href{https://doi.org/10.1103/PhysRevA.96.053608}{Phys. Rev. A \textbf{96}, 053608 (2017)}.
\bibitem{Kosterlitz1974}
J. M. Kosterlitz, The critical properties of the two-dimensional XY model, \href{https://doi.org/10.1088/0022-3719/7/6/005}{J. Phys. C \textbf{7}, 1046 (1974)}.
\bibitem{JoseEtAl1977}
J. V. Jos\'e, L. P. Kadanoff, S. Kirkpatrick, and D. R. Nelson, Renormalization, vortices, and symmetry-breaking perturbations in the two-dimensional planar model, \href{https://doi.org/10.1103/PhysRevB.16.1217}{Phys. Rev. B \textbf{16}, 1217 (1977)}.
\bibitem{FisherBarberJasnow1973}
M. E. Fisher, M. N. Barber, and D. Jasnow, Helicity modulus, superfluidity, and scaling in isotropic systems, \href{https://doi.org/10.1103/PhysRevA.8.1111}{Phys. Rev. A \textbf{8}, 1111 (1973)}.
\bibitem{MetropolisEtAl1953}
N. Metropolis, A. W. Rosenbluth, M. N. Rosenbluth, A. H. Teller, and E. Teller, Equation of state calculations by fast computing machines, \href{https://doi.org/10.1063/1.1699114}{J. Chem. Phys. \textbf{21}, 1087 (1953)}.
\bibitem{HalperinHohenbergMa1974}
B. I. Halperin, P. C. Hohenberg, and S.-k. Ma, Renormalization-group methods for critical dynamics: I. Recursion relations and effects of energy conservation, \href{https://doi.org/10.1103/PhysRevB.10.139}{Phys. Rev. B \textbf{10}, 139 (1974)}.
\bibitem{Hasenbusch2005}
M. Hasenbusch, The two-dimensional XY model at the transition temperature: A high-precision Monte Carlo study, \href{https://doi.org/10.1088/0305-4470/38/26/003}{J. Phys. A \textbf{38}, 5869 (2005)}.
\bibitem{FreitasDelvenneEsposito2020}
N. Freitas, J.-C. Delvenne, and M. Esposito, Stochastic and quantum thermodynamics of driven RLC networks, \href{https://doi.org/10.1103/PhysRevX.10.031005}{Phys. Rev. X \textbf{10}, 031005 (2020)}.
\bibitem{Nyquist1928}
H. Nyquist, Thermal agitation of electric charge in conductors, \href{https://doi.org/10.1103/PhysRev.32.110}{Phys. Rev. \textbf{32}, 110 (1928)}.
\bibitem{CilibertoEtAl2013}
S. Ciliberto, A. Imparato, A. Naert, and M. Tanase, Heat flux and entropy produced by thermal fluctuations, \href{https://doi.org/10.1103/PhysRevLett.110.180601}{Phys. Rev. Lett. \textbf{110}, 180601 (2013)}.
\bibitem{VaikuntanathanJarzynski2009}
S. Vaikuntanathan and C. Jarzynski, Dissipation and lag in irreversible processes, \href{https://doi.org/10.1209/0295-5075/87/60005}{EPL \textbf{87}, 60005 (2009)}.
\bibitem{Wolff1989}
U. Wolff, Collective Monte Carlo updating for spin systems, \href{https://doi.org/10.1103/PhysRevLett.62.361}{Phys. Rev. Lett. \textbf{62}, 361 (1989)}.
\bibitem{Kunsch1989}
H. R. K\"unsch, The jackknife and the bootstrap for general stationary observations, \href{https://doi.org/10.1214/aos/1176347265}{Ann. Statist. \textbf{17}, 1217 (1989)}.
\end{thebibliography}
\end{document}


\title{Supplemental Material for\texorpdfstring{\\}{ }
``Slow Modes Need Not Slow a Near-Carnot Engine''}

\author{Haojie Dong}
\affiliation{Department of Physics, Nanchang University, Nanchang 330031, China}
\author{Weiwei Zhang}
\affiliation{Department of Physics, Nanchang University, Nanchang 330031, China}
\author{Wu-Ming Liu}
\email{wmliu@iphy.ac.cn}
\affiliation{Beijing National Laboratory for Condensed Matter Physics,
Institute of Physics, Chinese Academy of Sciences, Beijing 100190, China}
\author{Jianhui Wang}
\email{wangjianhui@ncu.edu.cn}
\affiliation{Department of Physics, Nanchang University, Nanchang 330031, China}
\date{\today}
\maketitle

This Supplemental Material shows how a many-body engine can approach
Carnot efficiency even when its slowest driven modes do not track
their instantaneous equilibrium values during the thermal contacts.
We derive the efficiency--power scaling laws, analyze the harmonic
chain and the two-dimensional $XY$ model, and describe the proposed
circuit test.

\section{Derivation of main-text Eqs.~(1)--(3)}
\label{SM:sec:framework}
\label{SM:sec:criterion}
\label{SM:sec:weak-performance}
\label{SM:sec:periodic-response}
\label{SM:sec:spectral-entropy}
\label{SM:sec:gap-from-entropy}

For $H(J)=JH_0$, write $X=H_0$ and
$\pi_K=Z_N(K)^{-1}e^{-KX}$. On contact $\alpha$,
$dQ_\alpha=T_\alpha K\,d\langle X\rangle$. Integration by parts
around the periodic cycle gives
\begin{equation}
 \Sigma_{\rm cyc}=\oint\langle X\rangle\,dK
 =\beta_h\mathcal E_h+\beta_c\mathcal E_c,
 \label{SM:eq:cycleentropyidentity}
\end{equation}
where $\beta_\alpha=T_\alpha^{-1}$ and
$\mathcal E_\alpha=W_{{\rm on},\alpha}-\Delta F_\alpha^{\rm eq}$
\cite{EspositoVanDenBroeck2011,VaikuntanathanJarzynski2009,Seifert2005,Seifert2012,DingLiuXing2022}.
The equilibrium force integrates to zero because
$\langle X\rangle_K=-\partial_K\ln Z_N$.
Near-Carnot operation requires $T_c\Sigma_{\rm cyc}/Q_h\to0$.

Take finite-$N$ ergodic Markov generators that vary smoothly with $K$
and obey detailed balance with respect to $\pi_K$. At $K_0$, let
$\mathcal L_{\alpha,0}=r_\alpha\mathcal L_0$, with fixed,
size-independent $r_\alpha>0$. We choose $\mathcal L_0=\mathcal L_{h,0}$,
so $r_h=1$ and reference relaxation times are measured on the hot contact.
The time change $du=r_\alpha dt$ gives the common reference generator
and period $\mathcal T_r=c_r\tau$, where $c_r=r_h+r_c$.
Write $K(u)=K_0+\epsilon G(u/\mathcal T_r)$ for a fixed,
nonconstant, continuously differentiable unit-period profile $G$.
Expand at fixed $N,\tau$ before taking the scaling limit, retaining
entropy production at order $\epsilon^2$ and heat, work, and the
efficiency gap at order $\epsilon$.

The operator $-\mathcal L_0$ is self-adjoint and nonnegative in
$\langle f,g\rangle_0=\int d\boldsymbol\chi\,\pi_{K_0}f^*g$.
Writing $p-\pi_{K(u)}=\epsilon\pi_{K_0}\psi+O(\epsilon^2)$,
linearization gives
\cite{Kubo1957,BonancaDeffner2014,BrandnerSaitoSeifert2015,ProesmansCleurenVanDenBroeck2016}
\begin{equation}
 \partial_u\psi=\mathcal L_0\psi+\dot G\,\delta X,
 \qquad \psi(u+\mathcal T_r)=\psi(u),
 \label{SM:eq:periodiclagequation}
\end{equation}
where $\delta X=X-\langle X\rangle_{K_0}$ and
$\dot G=dG(u/\mathcal T_r)/du$.

Let $E_0(d\lambda)$ denote the spectral projection measure of
$-\mathcal L_0$. Define
$d\mu_N(\lambda)=N^{-1}\langle\delta X,E_0(d\lambda)\delta X\rangle_0$,
so that $C_X(u)/N=\int e^{-\lambda u}d\mu_N(\lambda)$
\cite{SawchukSivak2026}. Ergodicity and centering exclude the zero mode.
For Fourier coefficients $G_m$ and $\omega_m=2\pi m/\mathcal T_r$,
Eq.~\eqref{SM:eq:periodiclagequation} gives
$\psi_m=i\omega_m(-\mathcal L_0+i\omega_m)^{-1}\delta XG_m$.
Substituting this solution into
$\Sigma_{\rm cyc}^{(2)}=\epsilon^2\int_0^{\mathcal T_r}
\dot G\langle\delta X,\psi\rangle_0du$ and applying Parseval's identity gives
\begin{equation}
 \frac{\Sigma_{\rm cyc}^{(2)}}N
 =\epsilon^2\int_0^\infty F_G(\lambda\mathcal T_r)d\mu_N(\lambda),
 \qquad
 F_G(x)=\sum_{m\ne0}|G_m|^2
 \frac{(2\pi m)^2x}{x^2+(2\pi m)^2}.
 \label{SM:eq:periodicspectralresponse}
\end{equation}
This is the periodic spectral representation in main-text Eq.~(2).
With $a_G=\sum_{m\ne0}|G_m|^2>0$ and
$b_G=\int_0^1|G'|^2ds>0$,
$0<F_G(x)\le\min\{a_Gx,b_G/x\}$,
$F_G(x)=a_Gx+O(x^3)$ as $x\to0$, and $F_G(x)\sim b_G/x$
as $x\to\infty$.
The response expansion retains the full dependence on
$\lambda\mathcal T_r$, including modes that remain nearly frozen.
Weak-amplitude response therefore does not require every mode to
track instantaneous equilibrium.

For the leading driven local operator $\mathcal O$,
spatial integration of the scaling form
$u^{-2d_{\mathcal O}/z}\mathcal C_X(\bm r/u^{1/z})$ gives
$C_X(u)/N\sim u^{-\kappa}$, with $\kappa=(2d_{\mathcal O}-d)/z>0$
and $0<\int d^dx\,\mathcal C_X(\bm x)<\infty$
\cite{HohenbergHalperin1977,Henkel1992}.

We integrate the response coefficients in the regime
$\mathcal T_r/\tau_{\rm mic}\to\infty$ and
$\mathcal T_r/\tau_{\rm rel}\to0$, where $\tau_{\rm mic}$ is a
size-independent local time and $\tau_{\rm rel}^{-1}$ is the lowest
rate in the support of $d\mu_N$. Times and rates are expressed in
fixed microscopic units, so $\ln\tau$ and $\ln(1/\bar p)$ have
dimensionless arguments. Let $M_N(\lambda)=\mu_N([0,\lambda])$ and
$\sup_N\int d\mu_N<\infty$.
For $0<\kappa\le1$, take
\begin{equation}
 M_N(\lambda)=\frac{c_{\mu,\kappa}}{\kappa}\lambda^\kappa[1+o(1)],
 \qquad M_N(\lambda)\le C\lambda^\kappa\quad(0<\lambda\le\lambda_0),
 \label{SM:eq:forcespectralweight}
\end{equation}
with $c_{\mu,\kappa}>0$ and $N$-independent $C,\lambda_0>0$.
For every $e>0$, there are $L>1$, $\delta>0$, and $N_0$ such that
$|\kappa M_N(\lambda)/(c_{\mu,\kappa}\lambda^\kappa)-1|\le e$
for $N\ge N_0$ and $L/\tau_{\rm rel}\le\lambda\le\delta$.
For $\kappa>1$, take
$\zeta_N=\int\lambda^{-1}d\mu_N\to\zeta\in(0,\infty)$ and
\begin{equation*}
 \lim_{\delta\to0^+}\sup_N
 \int_{(0,\delta)}\lambda^{-1}d\mu_N(\lambda)=0.
\end{equation*}

For $0<\kappa<1$, rescaling $x=\lambda\mathcal T_r$ in
Eq.~\eqref{SM:eq:periodicspectralresponse} gives
$c_{\mu,\kappa}\mathcal T_r^{-\kappa}I_\kappa(G)$, where
$I_\kappa(G)=\int_0^\infty x^{\kappa-1}F_G(x)dx\in(0,\infty)$;
the kernel bounds control both ends of the integral.
For $\kappa=1$, the intermediate rates give, to leading order,
$(c_{\mu,1}b_G/\mathcal T_r)\int_{\mathcal T_r^{-1}}^{\tau_{\rm mic}^{-1}}
d\lambda/\lambda$, while the remaining rates contribute
$O(\mathcal T_r^{-1})$.
For $\kappa>1$, uniform integrability and $xF_G(x)\to b_G$
give $b_G\zeta/\mathcal T_r$.
With $f_\kappa(\tau)=\tau^{-\rho}(\ln\tau)^\ell$,
$\rho=\min\{\kappa,1\}$, and $\ell=1$ at $\kappa=1$ and $0$
otherwise, these
three branches become
\begin{equation}
 \frac{\Sigma_{\rm cyc}^{(2)}}N
 =[S_\kappa+o(1)]f_\kappa(\tau),\qquad
 S_\kappa=\epsilon^2
 \begin{cases}
 c_{\mu,\kappa} I_\kappa(G)c_r^{-\kappa},&0<\kappa<1,\\
 c_{\mu,1}b_G/c_r,&\kappa=1,\\
 b_G\zeta/c_r,&\kappa>1.
 \end{cases}
 \label{SM:eq:quadraticentropylaw}
\end{equation}
At fixed $N$ and $\tau$, the amplitude expansion gives
$\Sigma_{\rm cyc}/N=\Sigma_{\rm cyc}^{(2)}/N+O_{N,\tau}(\epsilon^3)$.
Taking the joint size--time limit of the quadratic term gives
main-text Eq.~(3). The constant implicit in the amplitude remainder
may depend on $N$ and $\tau$, so this argument establishes the law
for the response coefficient. 

To obtain the efficiency gap, we also need the heat absorbed on the hot
contact. The Gibbs identities
$\partial_K\langle X\rangle_K=-\operatorname{Var}_K(X)$ and
$S_N=\ln Z_N+K\langle X\rangle_K$ give
\begin{equation}
 \Delta S_N=\int_{K_-}^{K_+}K\operatorname{Var}_K(X)\,dK,
 \label{SM:eq:entropyintegral}
\end{equation}
where $\Delta S_N=S_N(K_-)-S_N(K_+)$.
Let $v_N(K)=N^{-1}\operatorname{Var}_K(X)$ converge uniformly to a
continuous positive $v(K)$ on a fixed neighborhood of $K_0$.
Then $\Delta S_N=N\Delta s+o(N)$, with
$\Delta s=\int_{K_-}^{K_+}Kv(K)\,dK$, and $dQ^{\rm qs}=T\,dS_N$
gives
\begin{equation}
 Q_h^{\rm qs}=T_h\Delta S_N,\qquad
 W_{\rm out}^{\rm qs}=(T_h-T_c)\Delta S_N,
 \qquad w_0=(T_h-T_c)\Delta s.
 \label{SM:eq:qswork}
\end{equation}
On an isolated stroke, $J=T K$ changes at fixed $K$ and fixed
distribution $p$, giving the work input
\begin{equation}
 W_{i\to f}^{\rm ad,on}=(T_f-T_i)K\langle X\rangle_p.
 \label{SM:eq:adiabaticwork}
\end{equation}

Set $s_{\rm cyc}=u/\mathcal T_r$, $s_{\rm cyc,1}=0$, $s_{\rm cyc,2}=r_h/c_r$,
$\Delta G=G(s_{\rm cyc,1})-G(s_{\rm cyc,2})>0$, and
$v_N=v_N(K_0)=\int d\mu_N\to v_0=v(K_0)>0$.
The endpoints are $K_+=K_0+\epsilon G(s_{\rm cyc,1})$ and
$K_-=K_0+\epsilon G(s_{\rm cyc,2})$.
The periodic solution of Eq.~\eqref{SM:eq:periodiclagequation} gives
\begin{equation}
 \begin{aligned}
 \langle X\rangle(s_{\rm cyc})&=\langle X\rangle_{K_0}
 +N\epsilon[-v_NG(s_{\rm cyc})+R_N(s_{\rm cyc})]+O_{N,\tau}(\epsilon^2),\\
 R_N(s_{\rm cyc})&=\int w_{\lambda\mathcal T_r}(s_{\rm cyc})d\mu_N(\lambda),
 \qquad w_x(s_{\rm cyc})=\int_0^\infty e^{-xv}G'(s_{\rm cyc}-v)dv.
 \end{aligned}
 \label{SM:eq:weak-actual-force}
\end{equation}
Integration by parts gives
$w_x(s_{\rm cyc})=G(s_{\rm cyc})-x\int_0^\infty e^{-xv}G(s_{\rm cyc}-v)dv$, hence
$\sup_{s_{\rm cyc}}|w_x(s_{\rm cyc})|\le C\min\{1,x^{-1}\}$.
For $0<\kappa\le1$, Eq.~\eqref{SM:eq:forcespectralweight} implies
\begin{equation*}
 \sup_{s_{\rm cyc}}|R_N(s_{\rm cyc})|\le C\left[M_N(\mathcal T_r^{-1})+
 \frac1{\mathcal T_r}\int_{\mathcal T_r^{-1}}^\infty
 \frac{d\mu_N(\lambda)}\lambda\right]
 =O[f_\kappa(\mathcal T_r)].
\end{equation*}
For $\kappa>1$, the bound is $C\zeta_N/\mathcal T_r$.
Both tend to zero in the joint limit.

Substituting Eq.~\eqref{SM:eq:weak-actual-force} into
$dQ_h=T_hK\,d\langle X\rangle$ gives the actual hot heat,
\begin{equation}
 \frac{Q_h}{N}=\epsilon T_hK_0
 [v_N\Delta G+R_N(s_{\rm cyc,2})-R_N(s_{\rm cyc,1})]+O_{N,\tau}(\epsilon^2).
 \label{SM:eq:weak-actual-heat}
\end{equation}
With $R_N\to0$ and $\Delta s=\epsilon K_0v_0\Delta G+o(\epsilon)$,
the balance $W_{\rm out}=\eta_CQ_h-T_c\Sigma_{\rm cyc}$ gives, at
these response orders,
\begin{equation}
 \frac{Q_h}{N}\to T_h\Delta s,\qquad
 \frac{W_{\rm out}}{N}\to w_0,\qquad
 \bar p=\frac{1+o(1)}{\tau}.
 \label{SM:eq:weak-normalized-power}
\end{equation}
Inserting Eqs.~\eqref{SM:eq:quadraticentropylaw} and
\eqref{SM:eq:weak-normalized-power} into
$\Delta\eta=T_c\Sigma_{\rm cyc}/Q_h$ and eliminating $\tau$ gives,
to leading order in the driving amplitude,
\begin{equation}
 \Delta\eta=[B_\kappa+o(1)]\bar p^{\,\rho}
 [\ln(1/\bar p)]^\ell,\qquad
 B_\kappa=\frac{T_cS_\kappa}{T_h\Delta s}>0.
 \label{SM:eq:weak-efficiency-power}
\end{equation}
This establishes main-text Eq.~(1) to leading order in the driving amplitude.

\section{Fixed-amplitude theory for quadratic media}
\label{SM:sec:chain}
\label{SM:sec:finite-spectrum}

\subsection{Definition of the lowest-mode tracking projection \texorpdfstring{$\mathcal A_1$}{A1}}
\label{SM:sec:tracking-projection}

At each sampled phase $i$, let $m_i$ be the mean lowest-mode observable
and $g_i$ its equilibrium reference at the same coupling. With overbars
denoting averages over the 64 phases (32 per contact), the tracking
projection is
\[
 \mathcal A_1=
 \frac{\sum_i(m_i-\bar m)(g_i-\bar g)}
      {\sum_i(g_i-\bar g)^2}.
\]
A frozen mode gives $\mathcal A_1=0$, and exact tracking gives
$\mathcal A_1=1$. For the harmonic chain, $m_i=r_1(t_i)=
a_1\langle y_1^2(t_i)\rangle$ and $g_i=1/K(t_i)$.
For the $XY$ model, $m_i=\langle Y_1(t_i)\rangle$ is the mean power
of the lowest spin-angle mode [Eq.~\eqref{SM:eq:modeobservable}], and
$g_i=1/\bar\Upsilon[K(t_i)]$ is its Gaussian reference, with
$\bar\Upsilon=\Upsilon/T$ the reduced helicity modulus.

\subsection{Exact harmonic-chain solution and derivation of main-text Eq.~(5)}

The sine-mode transformation
$y_k=\sqrt{2/(N+1)}\sum_{i=1}^N
\varphi_i\sin[\pi ki/(N+1)]$
of main-text Eq.~(4) gives the Hamiltonian and independent mode dynamics
\begin{equation}
 H_{\rm ch}(J)=\frac J2\sum_{k=1}^N a_k y_k^2,\qquad
 dy_k=-\Gamma J(t)a_k y_kdt+\sqrt{2\Gamma T_\alpha}\,dW_k,
 \label{SM:eq:quadratic-class}
\end{equation}
where \(a_k=4\sin^2[\pi k/(2(N+1))]\), the mobility \(\Gamma>0\)
is fixed, and the Wiener increments are independent.
Fix $T_h>T_c>0$ and $K_+>K_->0$. On each contact, $s=t/\tau$,
$J_\alpha(s)=T_\alpha K_\alpha(s)$, and the fixed nonconstant $C^2$ profiles
satisfy $K_h(0)=K_+$, $K_h(1)=K_-$, $K_c(s)=K_h(1-s)$,
$K_\alpha(s)\in[K_-,K_+]$, and $K_\alpha'(0)=K_\alpha'(1)=0$.
The isolated strokes preserve all coordinates and have total duration $o(\tau)$.
The Gaussian partition function gives
\begin{equation}
 \Delta S_N=Ns_0,\qquad s_0=\frac12\ln\frac{K_+}{K_-}>0,
 \label{SM:eq:chainqs}
\end{equation}
so $Q_h^{\rm qs}=T_hNs_0$ and $W_{\rm out}^{\rm qs}=(T_h-T_c)Ns_0$.

For $x=\tau a_k$ and $r_{\alpha,x}=a_k\langle y_k^2\rangle$,
the scaled-variance equation and its solution are
\begin{equation}
 \begin{aligned}
 r_{\alpha,x}'(s)&=2\Gamma T_\alpha x[1-K_\alpha(s)r_{\alpha,x}(s)],\\
 r_{\alpha,x}(s)&=\mathcal U_\alpha(s,0;x)r_{\alpha,x}(0)+b_\alpha(s;x),
 \end{aligned}
 \label{SM:eq:chaincovariance}
\end{equation}
where
\begin{equation*}
 \mathcal U_\alpha(s,v;x)=e^{-2\Gamma T_\alpha x\int_v^sK_\alpha(v')dv'},
 \qquad b_\alpha(s;x)=2\Gamma T_\alpha x\int_0^s\mathcal U_\alpha(s,v;x)dv.
\end{equation*}
With $\gamma_\alpha=\mathcal U_\alpha(1,0;x)$ and $b_\alpha=b_\alpha(1;x)$,
continuity and periodicity give the hot- and cold-contact initial values
\begin{equation}
 r_h^{\rm in}(x)=\frac{\gamma_cb_h+b_c}{1-\gamma_c\gamma_h},\qquad
 r_c^{\rm in}(x)=\gamma_hr_h^{\rm in}(x)+b_h.
 \label{SM:eq:chainfixedpoint}
\end{equation}
Since $0<\gamma_c\gamma_h<1$, the unique periodic state is a product
of zero-mean Gaussians with variances $r_{\alpha,x}/a_k$.
The drift points inward at $K_+^{-1}$ and $K_-^{-1}$, giving
$K_+^{-1}\le r_{\alpha,x}(s)\le K_-^{-1}$.

For one mode, $q_\alpha=(T_\alpha/2)\int_0^1K_\alpha r_{\alpha,x}'ds$
and $S_k=\tfrac12\ln(2\pi e\,r_{\alpha,x}/a_k)$.
Inserting Eq.~\eqref{SM:eq:chaincovariance} into
$\sigma_\alpha=\Delta S_{k,\alpha}-q_\alpha/T_\alpha$ gives
\begin{equation}
 \sigma_\alpha(x)=\Gamma T_\alpha x\int_0^1
 \frac{[1-K_\alpha(s)r_{\alpha,x}(s)]^2}{r_{\alpha,x}(s)}ds.
 \label{SM:eq:chainentropyproduction}
\end{equation}
It is positive for a nonconstant profile, since a zero integrand would
require both $r=1/K$ and $r'=0$.
The variance bounds give $\Delta s_{\rm def}(x)=s_0-s_x\ge0$, where
$s_x=\tfrac12\ln(r_c^{\rm in}/r_h^{\rm in})$. The contact balances
$q_h=T_h(s_x-\sigma_h)$ and $q_c=T_c(-s_x-\sigma_c)$, together with
$w_{\rm out}=q_h+q_c$, give the work-loss, hot-heat-deficit, and entropy kernels
\begin{equation}
 \begin{aligned}
 w_{\rm ex}(x)&=(T_h-T_c)\Delta s_{\rm def}(x)+T_h\sigma_h(x)+T_c\sigma_c(x),\\
 q_{\rm def}(x)&=T_h[\Delta s_{\rm def}(x)+\sigma_h(x)],\qquad
 \sigma(x)=\sigma_h(x)+\sigma_c(x).
 \end{aligned}
 \label{SM:eq:chainkernels}
\end{equation}
With $d\nu_N(a_{\rm m})=N^{-1}\sum_k\delta_{a_k}(da_{\rm m})$, the exact cycle observables are
\begin{equation}
 \begin{aligned}
 \frac{\Sigma_{\rm cyc}}N&=\int\sigma(\tau a_{\rm m})\,d\nu_N(a_{\rm m}),\\
 \frac{W_{\rm ex}}N&=\int w_{\rm ex}(\tau a_{\rm m})\,d\nu_N(a_{\rm m}),\\
 \frac{Q_h}N&=T_hs_0-\int q_{\rm def}(\tau a_{\rm m})\,d\nu_N(a_{\rm m}).
 \end{aligned}
 \label{SM:eq:exact-finite-spectrum}
\end{equation}
Here $W_{\rm ex}=W_{\rm out}^{\rm qs}-W_{\rm out}$ includes the
isolated-stroke work through the periodic first law.

Let $\bar K=\int_0^1K_h(s)ds$ and
$I=\int_0^1[K_h'(s)]^2/K_h(s)^3\,ds>0$.
Expanding the propagator and source to first order in $x$ in
Eqs.~\eqref{SM:eq:chaincovariance}--\eqref{SM:eq:chainfixedpoint} gives
$r_{\alpha,x}=\bar K^{-1}+O(x)$ uniformly in $s$, hence
\begin{equation}
 \begin{aligned}
 \sigma(x)&=c_0x+O(x^2),&
 c_0&=\frac{\Gamma(T_h+T_c)}{\bar K}
 \int_0^1[K_h(s)-\bar K]^2ds>0,\\
 w_{\rm ex}(x)&=(T_h-T_c)s_0+O(x),& q_{\rm def}(x)&=T_hs_0+O(x).
 \end{aligned}
 \label{SM:eq:general-slow-kernels}
\end{equation}
At large $x$, integration by parts in Eq.~\eqref{SM:eq:chaincovariance} gives
\begin{equation}
 r_{\alpha,x}(s)-K_\alpha(s)^{-1}
 =\frac{K_\alpha'(s)}{2\Gamma T_\alpha xK_\alpha(s)^3}+O(x^{-2}).
 \label{SM:eq:chainfastlag}
\end{equation}
The zero slopes at $s=0,1$ and periodicity make the lags there
$O(x^{-2})$. The expansion is uniform, and $\Delta s_{\rm def}(x)=O(x^{-2})$.
Equation~\eqref{SM:eq:chainentropyproduction} gives
$\sigma_\alpha(x)=I/(4\Gamma T_\alpha x)+O(x^{-2})$, so
\begin{equation}
 f(x)=\frac{b_f}{x}+O(x^{-2}),\qquad
 b_\sigma=\frac{I}{4\Gamma}\left(\frac1{T_h}+\frac1{T_c}\right),
 \quad b_{w_{\rm ex}}=\frac{I}{2\Gamma},\quad b_{q_{\rm def}}=\frac{I}{4\Gamma},
 \label{SM:eq:general-fast-kernels}
\end{equation}
for $f=\sigma,w_{\rm ex},q_{\rm def}$. These limits and continuity at $x>0$ give
\begin{equation}
 \sigma(x)\le C\min\{x,x^{-1}\},\qquad
 \max\{w_{\rm ex}(x),q_{\rm def}(x)\}\le C\min\{1,x^{-1}\},
 \label{SM:eq:chainuniformbounds}
\end{equation}
with $C$ independent of $N,\tau$.

For the chain, \(a_1\sim\pi^2/N^2\). Writing
\(q_k=\pi k/(N+1)\) gives \(a_k\sim q_k^2\) and the cumulative
mode count \(V_N(a_{\rm m})=\nu_N((0,a_{\rm m}])\) satisfies
\(V_N(a_{\rm m})\sim\sqrt{a_{\rm m}}/\pi\) for
\(N^{-2}\ll a_{\rm m}\ll1\), with
\(V_N(a_{\rm m})\le C\sqrt{a_{\rm m}}\) for
\(0<a_{\rm m}\le1\) and \(N\)-independent \(C\).
At equilibrium, Wick's theorem gives
\(C_X(t)=T^2(2J^2)^{-1}\sum_k e^{-2\Gamma Ja_kt}\).
The Gaussian low-wave-number integral yields
\begin{equation}
 \frac{C_{X_J}(t)}N\sim
 \frac{T^2}{4J^2\sqrt{2\pi\Gamma Jt}},\qquad 1\ll t\ll N^2.
 \label{SM:eq:chainforcecorrelation}
\end{equation}
Thus the driven-force exponent is \(\kappa=1/2\).
For \(f=w_{\rm ex},q_{\rm def},\sigma\), define
\begin{equation}
 A_f=\frac1{2\pi}\int_0^\infty x^{-1/2}f(x)dx>0.
 \label{SM:eq:chaincoefficients}
\end{equation}
These coefficients are finite and positive by the kernel limits above.
In the joint limit \(\tau\to\infty\), \(\tau/N^2\to0\), rescaling
\(x=\tau a_{\rm m}\) in Eq.~\eqref{SM:eq:exact-finite-spectrum}
uses the low-stiffness density \(da_{\rm m}/(2\pi\sqrt{a_{\rm m}})\).
The bounds in Eq.~\eqref{SM:eq:chainuniformbounds} control both ends
of the integral, giving
\begin{equation}
 \begin{aligned}
 W_{\rm ex}&=[A_W+o(1)]N\tau^{-1/2},\\
 Q_h&=T_hs_0N-[A_h+o(1)]N\tau^{-1/2},\\
 \Sigma_{\rm cyc}&=[A_\sigma+o(1)]N\tau^{-1/2},
 \end{aligned}
 \label{SM:eq:chaintotals}
\end{equation}
where $A_W=A_{w_{\rm ex}}$ and $A_h=A_{q_{\rm def}}$.
These limits establish the harmonic-chain scaling used in main-text Eq.~(5).
Since \(W_{\rm out}/N=w_0-W_{\rm ex}/N\to w_0=(T_h-T_c)s_0\),
the normalized power obeys \(\bar p=\tau^{-1}[1+o(1)]\).
Together with the entropy balance \(\Delta\eta=T_c\Sigma_{\rm cyc}/Q_h\),
this gives main-text Eq.~(5):
\begin{equation}
 \Delta\eta=[B_{\rm ch}+o(1)]\tau^{-1/2}
 =[B_{\rm ch}+o(1)]\bar p^{1/2},\qquad
 B_{\rm ch}=\frac{T_cA_\sigma}{T_hs_0}>0.
 \label{SM:eq:chainefficiency}
\end{equation}

At $J_{\rm ref}=T_hK_0$, $\tau_{\rm rel}=(2\Gamma J_{\rm ref}a_1)^{-1}
\propto N^2$. Counting $q_k\lesssim\tau^{-1/2}$ gives
$\Theta(N/\sqrt\tau)$ modes with $\tau a_k\lesssim1$.
For $\tau a_k\ll1$, $r_{\alpha,x}$ is nearly frozen and the cyclic
entropy is $O(\tau a_k)$; the lowest-mode modulation is $O(\tau/N^2)$.

\subsection{Extension to other quadratic media}

The chain calculation extends to other quadratic media. The mode dynamics
in Eq.~\eqref{SM:eq:quadratic-class} also applies to
\(H_N(J)=(J/2)\sum_k a_k y_k^2\), with a fixed mode basis and
stiffnesses \(0<a_k\le\Lambda\), where \(\Lambda\) is independent of
\(N\). Keeping the contact schedules and mobility specified above,
Eqs.~\eqref{SM:eq:chainqs}--\eqref{SM:eq:chainuniformbounds} remain valid.

Let $V_N(a_{\rm m})=\nu_N((0,a_{\rm m}])$ and $a_{{\rm IR},N}=\min_k a_k\to0$.
For $\kappa,c_\nu>0$, take
\begin{equation}
 V_N(a_{\rm m})=\frac{c_\nu}{\kappa}{a_{\rm m}}^\kappa[1+o(1)]
 \quad(a_{{\rm IR},N}\ll a_{\rm m}\ll1),\qquad
 V_N(a_{\rm m})\le Ca_{\rm m}^\kappa\quad(0<a_{\rm m}\le a_0),
 \label{SM:eq:uniform-mode-spectrum}
\end{equation}
with $a_0,C$ independent of $N$. Uniformity has the meaning specified
after Eq.~\eqref{SM:eq:forcespectralweight}, with $M_N$, $c_{\mu,\kappa}$,
and $\tau_{\rm rel}^{-1}$ replaced by $V_N$, $c_\nu$, and $a_{{\rm IR},N}$.
We take $\tau\to\infty$ and $\tau a_{{\rm IR},N}\to0$.
For $\kappa>1$, also take $\nu_N\Rightarrow\nu$. For $0<\delta\le a_0$,
integration by parts gives
\begin{equation}
 \int_{(0,\delta]}\frac{d\nu_N(a_{\rm m})}{a_{\rm m}}
 \le\frac{C\kappa}{\kappa-1}\delta^{\kappa-1},\qquad
 \int\frac{d\nu_N(a_{\rm m})}{a_{\rm m}}\longrightarrow
 \zeta_\nu\equiv\int\frac{d\nu(a_{\rm m})}{a_{\rm m}}\in(0,\infty).
 \label{SM:eq:inverse-mode-moment}
\end{equation}
At fixed $K_0=J_0/T_0$, Wick's theorem gives
\begin{equation}
 \frac{C_X(t)}N=\frac{1}{2K_0^2}
 \int e^{-2\Gamma J_0a_{\rm m}t}\,d\nu_N(a_{\rm m})
 \sim\frac{c_\nu\Gamma_{\rm E}(\kappa)}
 {2K_0^2(2\Gamma J_0t)^\kappa},
 \label{SM:eq:quadratic-force-spectrum}
\end{equation}
for $1\ll t\ll a_{{\rm IR},N}^{-1}$ in fixed microscopic units;
$\Gamma_{\rm E}$ is Euler's gamma function. Thus $\kappa$ is the
driven-force exponent of the main text.

For $f=\sigma,w_{\rm ex},q_{\rm def}$, define the finite positive coefficients
\begin{equation}
 \mathcal C_\kappa[f]=
 \begin{cases}
 c_\nu\displaystyle\int_0^\infty x^{\kappa-1}f(x)\,dx,&0<\kappa<1,\\[3pt]
 c_\nu b_f,&\kappa=1,\\[2pt]
 b_f\zeta_\nu,&\kappa>1.
 \end{cases}
 \label{SM:eq:finite-spectrum-coefficients}
\end{equation}
The spectral sum has the same $f_\kappa(\tau)=\tau^{-\rho}(\ln\tau)^\ell$
as in Sec.~\ref{SM:sec:framework}:
\begin{equation}
 \begin{aligned}
 \int f(\tau a_{\rm m})\,d\nu_N(a_{\rm m})
 &=[\mathcal C_\kappa[f]+o(1)]f_\kappa(\tau),\\
 \frac{\Sigma_{\rm cyc}}N
 &=\int\sigma(\tau a_{\rm m})\,d\nu_N(a_{\rm m})
 =[\mathcal C_\kappa[\sigma]+o(1)]f_\kappa(\tau).
 \end{aligned}
 \label{SM:eq:finite-spectrum-theorem}
\end{equation}
For $0<\kappa<1$,
Eq.~\eqref{SM:eq:uniform-mode-spectrum} gives
$\tau^\kappa d\nu_N(x/\tau)\Rightarrow c_\nu x^{\kappa-1}dx$ on compact
intervals in $(0,\infty)$. The normalized integrals below $x=\delta$
are bounded by $C\delta^{\kappa+1}$ for $\sigma$ and $C\delta^\kappa$
for $w_{\rm ex},q_{\rm def}$, and the tails above $x=M$ by
$CM^{\kappa-1}+O(\tau^{\kappa-1})$.
For $\kappa=1$, the middle interval $M/\tau<a_{\rm m}<\delta$ gives
$\int a_{\rm m}^{-1}d\nu_N(a_{\rm m})=[c_\nu+O(e)]\ln(\delta\tau/M)+O(1)$,
where $e$ is the relative spectral error; the two remaining intervals
contribute $O(\tau^{-1})$ at fixed $M,\delta$.
Taking the joint limit and then $M\to\infty$, $\delta,e\to0^+$ yields
the first two branches. For $\kappa>1$, $xf(x)\to b_f$ and
Eq.~\eqref{SM:eq:inverse-mode-moment} give
$\tau\int f(\tau a_{\rm m})d\nu_N(a_{\rm m})\to b_f\zeta_\nu$.

Applying Eq.~\eqref{SM:eq:finite-spectrum-theorem} to the work and heat
kernels in Eq.~\eqref{SM:eq:exact-finite-spectrum} gives $W_{\rm out}/N\to w_0=(T_h-T_c)s_0$ and $Q_h/N\to T_hs_0$.
Hence $\bar p=\tau^{-1}[1+o(1)]$, and
$\Delta\eta=T_c\Sigma_{\rm cyc}/Q_h$ gives
\begin{equation}
 \Delta\eta=[\mathcal B_\kappa+o(1)]\bar p^{\,\rho}
 [\ln(1/\bar p)]^\ell,\qquad
 \mathcal B_\kappa=\frac{T_c\mathcal C_\kappa[\sigma]}{T_hs_0}>0.
 \label{SM:eq:powergapcriterion}
\end{equation}
This establishes the exponents of main-text Eqs.~(1) and (3)
for the quadratic class at fixed driving amplitude.

\subsection{Numerical procedures for main-text Figs.~2 and 3}
\label{SM:sec:chain-figures}

We compute both figures from the deterministic evolution of the periodic
mode variances in Eq.~\eqref{SM:eq:chaincovariance}. The parameters are
$(T_h,T_c)=(1,0.8)$, $(K_-,K_+)=(1.3,1.5)$, and $\Gamma=1$.
With displacements in fixed units, the Langevin time unit is
$(\Gamma T_h)^{-1}$ for every $N$.
The hot and cold contacts follow the time-reversed schedules
\begin{equation*}
 K_h(s)=K_+-(K_+-K_-)(10s^3-15s^4+6s^5),\qquad K_c(s)=K_h(1-s).
\end{equation*}
\textit{Figure 2(a,b).---}
We tabulate the entropy produced, heat absorbed from the hot bath, and
work delivered per mode on 2201 logarithmically spaced values of
$x=\tau a$ between $10^{-7}$ and $10^4$. We divide each contact into
4096 equal steps and compose the hot and cold variance maps to
obtain the periodic initial values from Eq.~\eqref{SM:eq:chainfixedpoint}.
We then advance the lag $r-1/K$ with the coefficients held at their
midpoint values on each step and integrate the entropy rate by midpoint
quadrature. The contact entropy balances give the heat and work.
For each $N=2^6,2^7,\ldots,2^{16}$ and $\tau=N^{1/2},N^{2/3}$, we
evaluate cubic splines in $\ln x$ at all $N$ discrete values
$x_k=\tau a_k$ and sum the resulting mode contributions as in
Eq.~\eqref{SM:eq:exact-finite-spectrum}. Refining the calculation from 2048 steps and 1101 grid points changes
the efficiency gap by less than $4.1\times10^{-7}$ and the power by less
than $5.7\times10^{-9}$ in relative terms across all 22 operating points.

The mode sums give
$\Delta\eta=T_c\Sigma_{\rm cyc}/Q_h$ on the common horizontal axis and
$\bar p=[w_0N-W_{\rm ex}]/(w_0N\tau)$ in Fig.~2(a).
The dashed line in (a) uses $B_{\rm ch}\simeq0.0411$ calculated from
Eq.~\eqref{SM:eq:chaincoefficients} with $f=\sigma$. We evaluate the
integral by Simpson quadrature in $\ln x$ from $10^{-4}$ to $10^3$ and
add the two tails using the slow- and fast-mode asymptotes given below.
Figure~2(b) gives the total power $P=(w_0N/2)\bar p$ for each point in (a).
Along $\tau=N^a$ with $0<a<1$, Eq.~\eqref{SM:eq:chainefficiency} yields
$P\sim(w_0/2)(B_{\rm ch}/\Delta\eta)^{2(1-a)/a}$.
For example, at $\tau=256$ the $N=2^{16}$ and $2^{12}$ chains both give
$\Delta\eta\simeq0.00263$ and $\bar p\simeq0.00376$, with total powers
$1.762$ and $0.110$, respectively.

\textit{Figure 3(a).---}
At $N=2^{10}$ and $\tau=N^{1/2}=32$, we obtain the initial variance of each
of the modes $k=1,N$ from Eq.~\eqref{SM:eq:chainfixedpoint}.
We integrate Eq.~\eqref{SM:eq:chaincovariance} with the adaptive
eighth-order Runge--Kutta solver DOP853 and evaluate its solution
at 513 equally spaced phases per contact, including the endpoints.
Both modes have the same Gibbs reference $g(t)=1/K(t)$.
Over the full cycle the range of $r_1$ is $2.66\times10^{-5}$,
while $\max_t|r_N(t)-g(t)|=6.81\times10^{-4}$, or $0.66\%$ of
the reference excursion $1/K_- - 1/K_+=0.10256\ldots$.

\textit{Figure 3(b).---}
For the same $N=2^{10}$ chain, we use seven longer contacts
$\tau=N^a$ with $a=1.5,1.6,\ldots,2.1$. We recompute the periodic
initial variance for each duration and integrate with DOP853. We evaluate
$r_1$ and $1/K$ at $s=j/32$ on each contact, $j=1,\ldots,32$.
The horizontal scale uses the first-mode variance relaxation time
$\tau_{\rm rel}=(2\Gamma J_{\rm ref}a_1)^{-1}$, with
$J_{\rm ref}=T_h(K_-+K_+)/2=1.4$ and
$a_1=4\sin^2[\pi/(2(N+1))]$. The covariance evolves with the
instantaneous $J(t)$ throughout both strokes. The red circle marks
$\tau=N^{1.6}$ and the blue square $\tau=N^2$. An independent
integrating-factor calculation reproduces all seven tracking projections.

\textit{Figure 3(c).---}
To obtain the entropy curve $\sigma(x)$, we sum the two contact
integrals in Eq.~\eqref{SM:eq:chainentropyproduction} on 701
logarithmically spaced points from $x=10^{-4}$ to $10^3$, adding the
slowest-mode value $x_1$ from Fig.~3(a) to the grid. On each contact we propagate the lag
$r_{\alpha,x}-1/K_\alpha$ with the coefficients held at the midpoint
of each of 4096 equal steps and use midpoint quadrature for the entropy.
The slow and fast asymptotes are $c_0x$ and $b_\sigma/x$
from Eqs.~\eqref{SM:eq:general-slow-kernels} and
\eqref{SM:eq:general-fast-kernels}. For the fastest-mode marker we
integrate the entropy rate by adaptive quadrature along the continuous
solution used for Fig.~3(a). The two marked modes lie at
$x_1\simeq3.01\times10^{-4}$ and $x_N\simeq128$, with
$\sigma(x_1)\simeq2.19\times10^{-6}$ and
$\sigma(x_N)\simeq9.22\times10^{-5}$, respectively.

\section{Infrared theory of the \texorpdfstring{$XY$}{XY} engine and derivation of main-text Eq.~(7)}
\label{SM:sec:loss}

We derive the Gaussian infrared prediction for main-text Eq.~(7)
from the periodic mode dynamics
for $\tau_{\rm mic}\ll\tau\ll N$, at fixed $K_+>K_->K_{\rm BKT}$.
The effective description uses the projected physical force,
renormalized stiffness, and local model-A dynamics. Its application
to the microscopic engine assumes that omitted non-Gaussian and
vortex contributions, including memory generated by coarse graining,
are subleading in cyclic dissipation. Section~\ref{SM:sec:numerics}
compares these infrared predictions with microscopic simulations.

For the periodic square lattice of $N$ spins, write main-text Eq.~(6) as
\begin{equation}
 H_{XY}(\boldsymbol\theta;J)=JH_0(\boldsymbol\theta),
 \label{SM:eq:XY}
\end{equation}
where $H_0=-\sum_{\langle ij\rangle}\cos(\theta_i-\theta_j)$.
Writing $H_0=\sum_{\bm r}h_0(\bm r)$, Gaussian fixed-line theory gives
$\delta h_0\propto\delta[(\nabla\phi)^2]$ and
$\langle\partial_\mu\phi(\bm r)\partial_\nu\phi(0)\rangle=O(r^{-2})$
for the coarse-grained phase field $\phi$
\cite{Kosterlitz1974,JoseKadanoffKirkpatrickNelson1977}.
Wick contraction gives an integrable $O(r^{-4})$ connected bond-energy
correlation. Its spatial sum is uniformly finite for
$K\in[K_-,K_+]$, giving
\begin{equation}
 \frac{\operatorname{Var}_K(H_0)}{N}=v(K)+o(1),
 \label{SM:eq:varianceextensive}
\end{equation}
where $v(K)>0$ is the thermodynamic-limit correlation sum.
Substitution into Eq.~\eqref{SM:eq:entropyintegral} gives
\begin{equation}
 \Delta S_N=N\Delta s+o(N),
 \label{SM:eq:entropyextensive}
\end{equation}
with $\Delta s=\int_{K_-}^{K_+}Kv(K)\,dK>0$, fixing the reversible
heat and work through Eq.~\eqref{SM:eq:qswork}.

The equilibrium conditional free energy for a fixed coarse-graining map
$\phi=\mathsf P_{\rm cg}\boldsymbol\theta$ obeys
\begin{equation}
 \partial_JH_{\rm eff}[\phi;J]=\langle X_J\mid\phi\rangle,
 \label{SM:eq:conditionalforce}
\end{equation}
where the derivative holds $T$, $\mathsf P_{\rm cg}$, and the phase normalization
fixed. Its Gaussian part is $F_0+H_{\rm IR}$, with
\begin{equation}
 H_{\rm IR}=\frac{\Upsilon}{2}
 \sum_{\bm q\ne\bm 0}\widehat q^{\,2}|\phi_{\bm q}|^2,
 \label{SM:eq:IRHamiltonian}
\end{equation}
where $\Upsilon(T,J)$ is the renormalized helicity modulus,
$\widehat q^{\,2}=4\sin^2(q_x/2)+4\sin^2(q_y/2)$, and
$\phi_{\bm q}=N^{-1/2}\sum_{\bm r}\phi_{\bm r}e^{-i\bm q\cdot\bm r}$.
The Gaussian contribution to the centered projected force is
\begin{equation}
 \delta X_J^{\rm IR}=\frac{\partial_J\Upsilon}{2}
 \sum_{\bm q\ne0}\widehat q^{\,2}\delta|\phi_{\bm q}|^2.
 \label{SM:eq:forcematching}
\end{equation}
The configuration-independent term $\partial_JF_0$ disappears on centering.
Uniform rotation has no gradient energy and is excluded.
Each pair $\{\bm q,-\bm q\}$
provides two independent real coordinates,
$\sqrt2\operatorname{Re}\phi_{\bm q}$ and
$\sqrt2\operatorname{Im}\phi_{\bm q}$, with model-A dynamics
\cite{HohenbergHalperin1977},
\begin{equation}
 \dot y_{\bm q}=-D\widehat q^{\,2}y_{\bm q}+\xi_{\bm q},
 \label{SM:eq:modelA}
\end{equation}
with $D=\Gamma\Upsilon$ and
$\langle\xi_{\bm q}(t)\xi_{\bm q}(t')\rangle=2\Gamma T\delta(t-t')$.
Along each contact, $\Upsilon_\alpha(s)$ and $\Gamma_\alpha(s)$
are smooth and satisfy
$0<\Upsilon_{\min}\le\Upsilon\le\Upsilon_{\max}<\infty$ and
$0<\Gamma_{\min}\le\Gamma\le\Gamma_{\max}<\infty$.

Equation~\eqref{SM:eq:modelA} gives
\begin{equation*}
 \langle y_{\bm q}(t)y_{\bm q}(0)\rangle
 =\frac{T}{\Upsilon\widehat q^{\,2}}e^{-D\widehat q^{\,2}|t|}.
\end{equation*}
Equation~\eqref{SM:eq:forcematching} and the Gaussian identity
$\operatorname{cov}[y^2(t),y^2(0)]=2\langle y(t)y(0)\rangle^2$
give the Gaussian infrared force correlation
\begin{equation}
 \beta\langle\delta X_J^{\rm IR}(t)\delta X_J^{\rm IR}(0)\rangle
 =\frac{T(\partial_J\Upsilon)^2}{2\Upsilon^2}
 \sum_{\bm q\ne0}e^{-2D\widehat q^{\,2}t}.
 \label{SM:eq:forcecorrelation}
\end{equation}
For $\tau_{\rm mic}\ll t\ll N/D$, the two-dimensional Gaussian
integral gives $\sum_{\bm q\ne0}e^{-2Dq^2t}\sim N/(8\pi Dt)$,
giving the $\kappa=1$ Gaussian tail used in the main text.

Use fixed smooth monotone profiles $J_\alpha(s)$, with $s=t/\tau$,
$J_\alpha'(0)=J_\alpha'(1)=0$, and $\alpha=h,c$; primes denote $d/ds$.
Evaluate $\Upsilon_\alpha$, $\Gamma_\alpha$, and $D_\alpha$ along these
profiles. The scaled variance $r_{\alpha,\bm q}=\widehat q^{\,2}\langle y_{\bm q}^2\rangle$
has lag $\delta r_{\alpha,\bm q}=r_{\alpha,\bm q}-T_\alpha/\Upsilon_\alpha$,
which obeys
\begin{equation}
 \frac{d\delta r_{\alpha,\bm q}}{ds}
 =-2xD_\alpha(s)\delta r_{\alpha,\bm q}+f_\alpha(s),
 \label{SM:eq:lagdynamics}
\end{equation}
where $x=\tau\widehat q^{\,2}$ and
$f_\alpha=T_\alpha\Upsilon_\alpha'/\Upsilon_\alpha^2$.
Define the propagator
$\mathcal U_\alpha(s,v;x)=\exp[-2x\int_v^sD_\alpha(v')\,dv']$.
The integrating-factor solution with zero initial lag is
\begin{equation}
 \delta r_\alpha^{(0)}(s,x)=\int_0^s f_\alpha(v)\mathcal U_\alpha(s,v;x)\,dv.
 \label{SM:eq:contactlagsolution}
\end{equation}
Its excess-work kernel is
\begin{equation}
 \Phi_\alpha(x)=\frac12\int_0^1
 \Upsilon_\alpha'(s)\delta r_\alpha^{(0)}(s,x)\,ds.
 \label{SM:eq:modekernel}
\end{equation}
It is bounded for $x\lesssim1$. For $x\gg1$, integration by parts in
Eq.~\eqref{SM:eq:contactlagsolution}, using $f_\alpha(0)=0$, gives
\begin{equation}
 \delta r_\alpha^{(0)}(s,x)
 =\frac{f_\alpha(s)}{2xD_\alpha(s)}
 -\frac{1}{2x}\int_0^s
 \left(\frac{f_\alpha}{D_\alpha}\right)'(v)\mathcal U_\alpha(s,v;x)\,dv.
 \label{SM:eq:lagparts}
\end{equation}
The lower bound on $D_\alpha$ makes the second term $O(x^{-2})$
uniformly in $s$. Substitution into Eq.~\eqref{SM:eq:modekernel} gives
\begin{equation}
 \Phi_\alpha(x)=\frac{2\pi C_\alpha}{x}+O(x^{-2}),
 \label{SM:eq:kernelasymptotic}
\end{equation}
with
\begin{equation}
 C_\alpha=\frac{T_\alpha}{8\pi}
 \int_0^1\frac{[\Upsilon_\alpha'(s)]^2}
 {\Gamma_\alpha(s)\Upsilon_\alpha(s)^3}\,ds.
 \label{SM:eq:pathcoefficient}
\end{equation}
For $\Upsilon_\alpha'\not\equiv0$, $C_\alpha>0$.

The independent-real-mode density is $(N/2\pi)q\,dq$.
With $q_{\min}=2\pi/N^{1/2}$ and a fixed infrared cutoff $q_{\max}$, summing
Eq.~\eqref{SM:eq:modekernel} gives the zero-initial-lag contact loss
\begin{equation}
 \mathcal E_\alpha^{(0)}
 =\frac{N}{2\pi}\int_{q_{\min}}^{q_{\max}}
 q\,\Phi_\alpha(\tau q^2)\,dq+O(N/\tau).
 \label{SM:eq:modesum}
\end{equation}
The bounded kernel below $q=\tau^{-1/2}$ contributes $O(N/\tau)$.
Above this cutoff, Eq.~\eqref{SM:eq:kernelasymptotic} gives
$(NC_\alpha/\tau)\int dq/q$, while the $O(x^{-2})$ remainder and modes above the fixed infrared cutoff
contribute $O(N/\tau)$ within the Gaussian description. Thus
\begin{equation}
 \mathcal E_\alpha^{(0)}
 =\frac{NC_\alpha}{2\tau}\ln\tau+O(N/\tau).
 \label{SM:eq:contactloss}
\end{equation}
For input lag $\delta r_\alpha^{\rm i}$, add
$\delta r_\alpha^{\rm i}\mathcal U_\alpha(s,0;x)$ to
Eq.~\eqref{SM:eq:contactlagsolution}. The endpoint map is
$\delta r_\alpha^{\rm f}=\gamma_\alpha\delta r_\alpha^{\rm i}+g_\alpha$,
where $\gamma_\alpha=\mathcal U_\alpha(1,0;x)$ and
$g_\alpha=\delta r_\alpha^{(0)}(1,x)$.
The identity $\Upsilon(T,K)=T\bar\Upsilon(K)$ follows by taking
the derivative with respect to the boundary twist $\theta_{\rm tw}$ of $F=-T\ln Z(K,\theta_{\rm tw})$, so fixed-$K$ isolated
strokes preserve both the configuration and $r^{\rm eq}$.
Composing the contact maps and imposing periodicity gives the
initial hot-contact lag
\begin{equation}
 \delta r_{\bm q}^{\rm per}
 =\frac{\gamma_cg_h+g_c}{1-\gamma_h\gamma_c}.
 \label{SM:eq:XYperiodiclag}
\end{equation}
With $r_\pm^{\rm eq}=1/\bar\Upsilon(K_\pm)$,
$g_h(0)=-g_c(0)=r_+^{\rm eq}-r_-^{\rm eq}$, so
the numerator is $O(x)$ as $x\to0$; the denominator is linear in $x$
with positive coefficient. Hence the periodic lag is bounded and the
$O(N/\tau)$ modes with $x\le1$ contribute $O(N/\tau)$.

For $x\gg1$, Eq.~\eqref{SM:eq:lagparts} and $f_\alpha(1)=0$ give
$g_\alpha=O(x^{-2})$. Equation~\eqref{SM:eq:XYperiodiclag} then gives
the same bound for the periodic endpoint lag.
The resulting contact-work and isolated-stroke corrections sum to
$O(N/\tau)$, using
$N\int_{\tau^{-1/2}}^{q_{\max}} q\,dq/(\tau q^2)^2=O(N/\tau)$.
For integer winding numbers $w_x,w_y$ with
$\langle w_x^2+w_y^2\rangle=O(1)$, the projected physical winding energy
$E_{\bm w}=2\pi^2J(\partial_J\Upsilon)(w_x^2+w_y^2)$ adds $O(1)$ corrections,
which are subleading for $\tau\ll N$.

For the diffusive-scale sequence $\tau=cN$ with fixed $c>0$,
the lowest modes have $x=O(1)$ and contribute $O(N/\tau)$.
Using
$\sum_{0<|\bm q|<q_{\max}}\widehat q^{-2}
=(N/4\pi)\ln N+O(N)$ in Eq.~\eqref{SM:eq:kernelasymptotic} gives
\begin{equation*}
 \mathcal E_\alpha^{(0)}
 =\frac{NC_\alpha}{2\tau}\ln N+O(N/\tau)
 =\frac{NC_\alpha}{2\tau}\ln\tau+O(N/\tau).
\end{equation*}
The periodic and winding corrections remain $O(N/\tau)$.
Thus this sequence and $\tau\ll N$ have the same leading slope
against $\ln\tau$, with different constant terms from the infrared
cutoff and $c$. This is the basis for the common-slope comparison
in Fig.~4(c) of the main text.

For reverse schedules and Metropolis time in sweeps, $D=D(K)$, so
Eq.~\eqref{SM:eq:pathcoefficient} gives
$C_h=T_hA_{\rm IR}$ and $C_c=T_cA_{\rm IR}$, where
\begin{equation*}
 A_{\rm IR}=\frac{1}{8\pi}\int_0^1
 \frac{[\partial_s\ln\bar\Upsilon(K_h(s))]^2}{D(K_h(s))}\,ds.
\end{equation*}

For the periodic Gaussian state, the contact excess work is
$\mathcal E_\alpha=W_{{\rm on},\alpha}-\Delta F_\alpha^{\rm eq}$.
Equation~\eqref{SM:eq:contactloss} and the periodic-input bound give
\begin{equation}
 \mathcal E_\alpha
 =\frac{NC_\alpha}{2\tau}\ln\tau+O(N/\tau).
 \label{SM:eq:periodiccontactloss}
\end{equation}
Adding the $O(N/\tau)$ isolated-stroke correction from
Eq.~\eqref{SM:eq:adiabaticwork} to $\mathcal E_h+\mathcal E_c$ gives
the full-cycle work loss
\begin{equation}
 \frac{W_{\rm ex}}{N}
 =\left[\frac{C_h+C_c}{2}+o(1)\right]\frac{\ln\tau}{\tau}.
 \label{SM:eq:XYmainwork}
\end{equation}
The periodic entropy identity \eqref{SM:eq:cycleentropyidentity}
weights the same contact losses by $\beta_\alpha$, giving
\begin{equation}
 \frac{\Sigma_{\rm cyc}}{N}
 =\left[\frac{\beta_hC_h+\beta_cC_c}{2}+o(1)\right]
 \frac{\ln\tau}{\tau}.
 \label{SM:eq:XYmainentropy}
\end{equation}

For endpoint energy deviations $\delta E_h^{\rm i,f}$ from equilibrium,
subtracting the quasistatic contact first law from the actual one gives
\begin{equation}
 Q_h-Q_h^{\rm qs}
 =\delta E_h^{\rm f}-\delta E_h^{\rm i}-\mathcal E_h.
 \label{SM:eq:heatdifference}
\end{equation}
The projected physical energy is $J\langle X_J\mid\phi\rangle$.
Its Gaussian contribution, from Eq.~\eqref{SM:eq:forcematching}, gives
the endpoint energy deviation
\begin{equation*}
 \delta E_\alpha^{\rm IR}
 =\frac{J_\alpha\partial_{J_\alpha}\Upsilon_\alpha}{2}
 \sum_{\bm q\ne0}\delta r_{\alpha,\bm q}.
\end{equation*}
The prefactor is bounded on the fixed path. The bounded slow-mode lag
and $O(x^{-2})$ fast-mode endpoint lag thus give
$\delta E_h^{\rm i,f}=O(N/\tau)$ by the same mode sums. Together with
Eq.~\eqref{SM:eq:periodiccontactloss}, this gives
$Q_h-Q_h^{\rm qs}=O(N\ln\tau/\tau)$. Since
$Q_h^{\rm qs}=T_h\Delta S_N$, Eq.~\eqref{SM:eq:entropyextensive} yields
\begin{equation}
 \frac{Q_h}{N}=T_h\Delta s+o(1).
 \label{SM:eq:XYmainheat}
\end{equation}
The entropy balance $\Delta\eta=T_c\Sigma_{\rm cyc}/Q_h$ gives
\begin{equation}
 \Delta\eta=[B_{XY}+o(1)]\frac{\ln\tau}{\tau},
 \label{SM:eq:XYmaingap}
\end{equation}
where $B_{XY}=T_c(\beta_hC_h+\beta_cC_c)/(2T_h\Delta s)>0$.
Equations~\eqref{SM:eq:qswork}, \eqref{SM:eq:entropyextensive}, and
\eqref{SM:eq:XYmainwork} give $W_{\rm out}/N\to w_0=(T_h-T_c)\Delta s$.
Thus the normalized power $\bar p=2P/(w_0N)$ obeys
\begin{equation}
 \bar p=\frac{1+o(1)}{\tau}.
 \label{SM:eq:XYnormalizedpower}
\end{equation}
Substituting Eq.~\eqref{SM:eq:XYnormalizedpower} into
Eq.~\eqref{SM:eq:XYmaingap} gives
$\Delta\eta=[B_{XY}+o(1)]\bar p\ln(1/\bar p)$, giving
the Gaussian infrared prediction in main-text Eq.~(7).

\section{Numerical methods for the \texorpdfstring{$XY$}{XY} engine}
\label{SM:sec:numerics}

\subsection{Simulation protocol and observables}

We use random-site Metropolis updates \cite{Metropolis1953} on
$2^{16}$ equally spaced angles in $[0,2\pi)$. Proposed increments are uniform on
grid values in $[-1.2,1.2]$, with acceptance
$\min\{1,e^{-\Delta H/T}\}$. A sweep comprises $N$ attempts.
Initialization uses 300 Wolff sweeps \cite{Wolff1989} and
$\max(2000,5N)$ local sweeps; subsequent dynamics is local.
The parameters are $(T_h,T_c)=(1,0.8)$ and
$(K_-,K_+)=(1.3,1.5)$, above $K_{\rm BKT}\simeq1.12$
\cite{Hasenbusch2005}. Each contact follows
\begin{equation}
 K(s)=K_{\rm in}+(K_{\rm out}-K_{\rm in})(10s^3-15s^4+6s^5),
 \label{SM:eq:quinticprotocol}
\end{equation}
with $s=t/\tau$, hot path $K_+\to K_-$, and reversed cold path.
Half of each parameter change precedes a sweep at its midpoint
coupling; the remainder follows it. Fixed-spin changes contribute
$TH_0\delta K$ to work, accepted moves contribute energy changes
to heat, and isolated rescalings contribute $(T_f-T_i)KH_0$ to work.

We use eight replicas at each of $N=2^8,9\cdot 2^6,2^{10},9\cdot 2^8,2^{12}$ for both
$\tau=4N^{1/2}$ and $\tau=N$, with two additional sizes, $N=9\cdot 2^{10},2^{14}$,
for the shorter protocol.
After discarding $\max(30,3N^{1/2}/4)$ and 30 cycles, respectively,
we record 256 cycles per replica, or 512 at $(N,\tau)=(2^{12},256)$.
The $N=9\cdot 2^{10}$ estimate uses a 1024-cycle continuation after 256
additional discarded cycles, continuing all eight configurations
and random-number-generator states; these lengths were fixed
before generating the additional records.

Cycle means give $W_{\rm out}=-\langle w_{\rm on}\rangle$,
$Q_\alpha=\langle q_\alpha\rangle$, and $P=W_{\rm out}/(2\tau)$.
With $\delta E=w_{\rm on}+q_h+q_c$, the control-variate estimator
$\Sigma_{\rm cyc}=\langle-q_h/T_h-q_c/T_c+\delta E/T_h\rangle$
reduces endpoint noise without changing the periodic-state mean.
We use $\eta=\eta_C-T_c\Sigma_{\rm cyc}/Q_h$ and check the
finite-sampling relation
$\eta Q_h-W_{\rm out}=\eta_C\langle\delta E\rangle$.
Thermodynamic standard errors are the largest of the between-replica and
16-, 32-, and 64-cycle batch estimates.
Replicas have equal weight. For the paired half-record differences, we compute approximate
confidence intervals using Student's $t$ distribution with seven
degrees of freedom.

For mode measurements, remove uniform rotation using
$\bar\theta=\arg\sum_j e^{i\theta_j}$ and
$\vartheta_j=\operatorname{Arg}e^{i(\theta_j-\bar\theta)}$, and define
\begin{equation}
 Y_n=\frac{\widehat q_n^{\,2}}{2N}
 \left[|\vartheta_{(q_n,0)}|^2+|\vartheta_{(0,q_n)}|^2\right],
 \label{SM:eq:modeobservable}
\end{equation}
where $\vartheta_{\bm q}=\sum_j\vartheta_j e^{-i\bm q\cdot\bm r_j}$,
$q_n=2\pi n/N^{1/2}$, and $\widehat q_n=2\sin(\pi n/N^{1/2})$.
Eight equilibrium replicas per size $N\le2^{12}$ and coupling
$K=1.3,1.4,1.5$ are sampled every eight sweeps for $2^{18}$ sweeps.
At $K=1.4$, normalized autocorrelations pool separately centered,
pair-count-normalized autocovariances. Unweighted free-amplitude
exponential fits for $n=1,2,3$ use the first contiguous interval
$0.15<\mathcal R_n<0.9$, at least three lag points, and maximum
lag $N$; whole-replica deletions give errors. We denote the fitted
decay times by $\tau_n$ and use the lowest-mode time $\tau_1$ to
estimate the slowest spin-wave relaxation time $\tau_{\rm rel}$.

We sample $Y_1$ at times $j\tau/32$, $j=1,\ldots,32$, measured
from the start of each contact. For each observable, let $x$ and $r$
denote its driven and reference profiles after subtracting their
respective means over all 64 phases. With
$\langle x,r\rangle=64^{-1}\sum_{i=1}^{64}x_i r_i$, the tracking
projection $\mathcal A_1$ and the root-mean-square (RMS) amplitude
ratio are
\begin{equation}
 \mathcal A_1=\frac{\langle x,r\rangle}{\langle r,r\rangle},
 \qquad
 R_{\rm rms}=\sqrt{\frac{\langle x,x\rangle}{\langle r,r\rangle}}.
 \label{SM:eq:trackingamplitude}
\end{equation}
Here $\mathcal A_1$ has the same definition as for the harmonic
chain in Sec.~\ref{SM:sec:tracking-projection}.
For $\mathcal A_1$, the reference is $1/\bar\Upsilon[K(t)]$, where
\begin{equation*}
 \bar\Upsilon=\frac{K}{2N}\sum_{\alpha=x,y}
 \left\langle\sum_i\cos(\theta_i-\theta_{i+\hat\alpha})\right\rangle
 -\frac{K^2}{2N}\sum_{\alpha=x,y}
 \left\langle\left[\sum_i\sin(\theta_i-\theta_{i+\hat\alpha})\right]^2\right\rangle.
\end{equation*}
The RMS test instead uses the bond-gradient observable
$Y_1^\nabla=(2N)^{-1}\sum_{\alpha=x,y}
|\sum_i\operatorname{Arg}e^{i(\theta_{i+\hat\alpha}-\theta_i)}
e^{-2\pi i r_{i\alpha}/N^{1/2}}|^2$
and its own measured equilibrium mean.
Shape-preserving cubic Hermite interpolation at the three couplings
is applied to $\bar\Upsilon$ before inversion and directly to the
bond-gradient reference. The 5000-draw bootstrap resamples whole engine
replicas and independent equilibrium replicas, sharing reference
draws across durations. Projection intervals are basic-bootstrap
intervals. For RMS bounds, the 95th percentile distance between
resampled and observed reference-normalized profiles defines a
confidence-ball radius; the triangle inequality supplies norm bounds.
These pointwise bounds include reference sampling uncertainty,
not systematic interpolation bias.

\subsection{Lowest-mode response and scaling tests}

\begin{figure}[tb]
 \centering
 \includegraphics[width=0.62\textwidth]{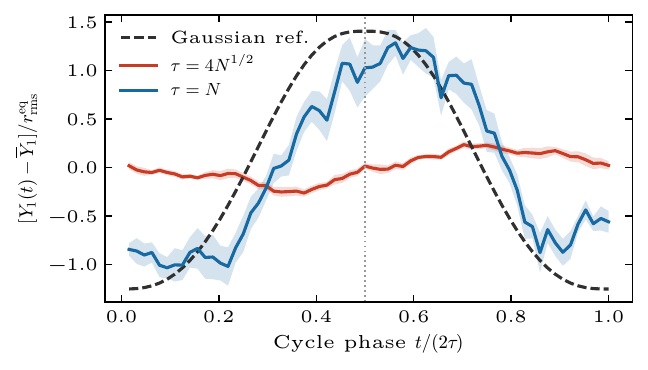}
 \caption{Lowest-mode response at $N=2^{12}$ for $\tau=4N^{1/2}=256$ and $\tau=N$.
 The centered $Y_1$ profiles and Gaussian equilibrium reference are
 normalized by the reference RMS. The dotted line separates contacts;
 shading shows one whole-replica bootstrap standard error, including
 reference uncertainty.}
 \label{SM:fig:periodicmode}
\end{figure}

An unweighted log--log fit gives
$\tau_1\simeq0.114N^{z_{\rm eff}/2}$ sweeps and
$z_{\rm eff}=2.073\pm0.040$ ($95\%$ interval $[1.979,2.167]$),
consistent with diffusion. Along $\tau=4N^{1/2}$, the measured
$\tau/\tau_1$ decreases from $1.76$ to $0.40$ between
$N=2^8$ and $2^{12}$; along $\tau=N$, it ranges from $6.40$ to $7.04$.
Figure~\ref{SM:fig:periodicmode} shows the $N=2^{12}$ response.
Its bond-gradient RMS ratio is $0.170$ ($95\%$ interval
$[0.075,0.265]$) for $\tau=4N^{1/2}$, and $0.952$ ($[0.551,1.353]$)
for $\tau=N$; reference, block-resampling~\cite{Kunsch1989}, and half-record
controls preserve short-contact attenuation.
The $4N$ contacts at $N=2^8,9\cdot 2^6,2^{10}$ use eight independent
replicas per size, each with 30 discarded and 256 production cycles, as do
the $2N$ contacts at the two smaller sizes and the $8N$ contact at $N=2^8$. The projection is near $0.7$ for $\tau=N$ [main-text Fig.~4(b)] and ranges from
$0.899$ to $0.980$ for the longer contacts. For $\tau=2N$, the projections
at $N=2^8$ and $N=9\cdot 2^6$ are $0.899$ and $0.955$,
with pointwise $95\%$ intervals $[0.798,0.982]$ and $[0.902,1.004]$, respectively.
For $\tau=4N$,
the projections are $0.980$, $0.945$, and $0.926$ in order of increasing $N$,
with pointwise $95\%$ intervals $[0.909,1.051]$, $[0.854,1.040]$, and $[0.850,0.993]$, respectively.

\begin{figure}[tb]
 \centering
 \includegraphics[width=0.94\textwidth]{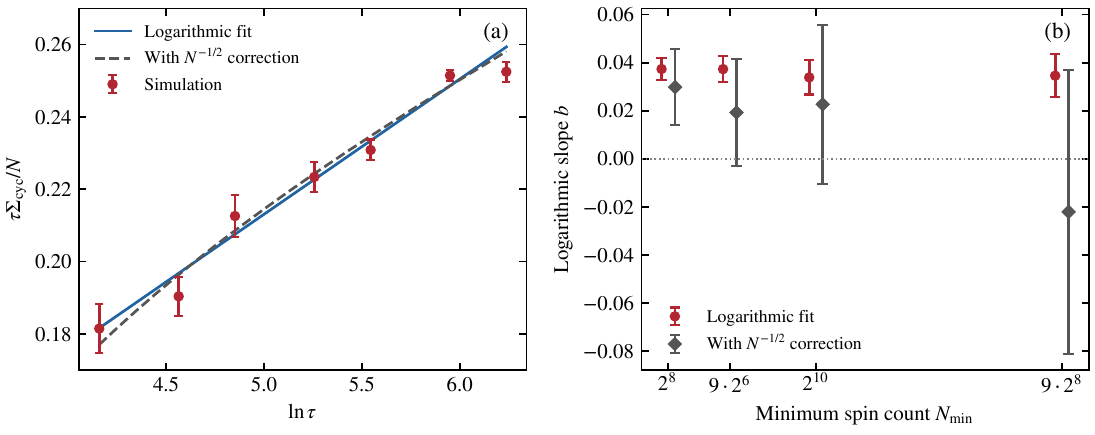}
 \caption{Finite-size tests along $\tau=4N^{1/2}$.
 (a) Scaled entropy production with logarithmic and $N^{-1/2}$-corrected
 fits; bars show conservative standard errors.
 (b) Logarithmic coefficient versus minimum retained spin count $N_{\min}$, with
 and without the correction; bars show approximate $95\%$ sampling
 intervals conditional on each fit. Size-cut estimates share data.}
 \label{SM:fig:fss}
\end{figure}

For main-text Fig.~4(c), unweighted fitting of
$\tau\Sigma_{\rm cyc}/N=b\ln\tau+b_{0,j}$ with one intercept per
sequence gives $b=0.0359\pm0.0050$ from seven short-contact and five long-contact points.
Errors propagate the conservative point variances.
For the seven $\tau=4N^{1/2}$ sizes alone, inverse-variance fitting gives
$b=0.03736\pm0.00226$ [Fig.~\ref{SM:fig:fss}(a)]; lower size cutoffs $N_{\min}=2^{10},9\cdot 2^8$ give
$0.03387\pm0.00347$ and $0.03459\pm0.00431$
[Fig.~\ref{SM:fig:fss}(b)]. Adding $dN^{-1/2}$ gives
$b=0.02983\pm0.00771$. Since both $1/\tau$ and $\tau/N$
scale as $N^{-1/2}$ on this sequence, that diagnostic correction cannot
separate finite-time and finite-size effects. Standardized residual
sums are $12.51$ and $11.47$ for five and four degrees of freedom,
respectively; the correction does not remove the excess scatter.

An independent equilibrium-force calculation uses
$\mathcal C(m)=N^{-1}\langle\delta H_0(m)\delta H_0(0)\rangle$
at $K_0=1.4$. For $K_j=K_0+\epsilon g_j$ with unit-halfwidth
quintic profile $g_j$ and period $L=2\tau$, let
$v_j=(g_{j+1}-g_{j-1})/2$ and
$A_m=\sum_{j=0}^{L-1}v_jv_{j+m}$ with cyclic indices.
Midpoint linear response gives
\[
 \mathcal Q(\tau)\equiv\lim_{\epsilon\to0}
 \frac{\tau\langle\Sigma_{\rm cyc}\rangle}{N\epsilon^2}
 =\tau\left[\frac12\mathcal C(0)A_0+
 \sum_{m=1}^{\infty}\mathcal C(m)A_m\right].
\]
At $N=2^{14}$, 24 trajectories record $H_0$ every sweep for $2^{20}$
sweeps; eight separate $2^{19}$-sweep trajectories, sampled every
eight sweeps, calibrate the $x$-direction stiffness, its covariance
derivative, and $D$. The latter extrapolates
$[2\widehat q_n^{\,2}\tau_n]^{-1}$ by unweighted linear regression against
$\widehat q_n^{\,2}$ for $n=1,2,3$.
The Gaussian prediction follows Eq.~\eqref{SM:eq:forcecorrelation},
with squared-rate integral $80/7$ for the unit-halfwidth cycle.
In both estimates, we weight correlations by a factor that decreases
linearly from one at zero time separation to zero at four driving periods.
Over $\tau=128,256,512,1024$, ordinary-least-squares microscopic
and Gaussian slopes are
$3.401\pm0.193$ and $2.712\pm0.196$, with force-replica and
calibration-jackknife standard errors; their Welch $95\%$
difference interval is $[0.117,1.259]$.
The shifted window $256$--$2048$ gives $[-0.566,1.022]$.

Paired early/late fits along $\tau=4N^{1/2}$ give a slope-difference
$95\%$ interval $[-0.00785,0.01196]$; thermodynamic half-record
contrasts in the extended $N=9\cdot 2^{10}$ run also include zero.
Nevertheless, its row-averaged squared winding
$N^{-1/2}\sum_y[(2\pi)^{-1}\sum_x
\operatorname{Arg}e^{i(\theta_{x+1,y}-\theta_{x,y})}]^2$
retains detectable drift ($95\%$ interval
$[-0.001503,-0.000155]$). 
The simulations support suppressed slow-mode modulation and a
positive finite-range logarithmic trend.

\FloatBarrier

\section{RC-ladder mapping, heat, and work}
\label{SM:sec:circuit}

The proposed ladder consists of $N+1$ identical grounded capacitors
$C_{\rm e}(t)$ linked by $N$ resistors $R_{\rm e}$. Its energy is
$H=\sum_{j=0}^Ne_j^2/(2C_{\rm e})$. At zero total charge, the transformation
$e_j=e_*(\varphi_{j+1}-\varphi_j)$, with
$\varphi_0=\varphi_{N+1}=0$, gives
\begin{equation}
 H=\frac{J(t)}2\boldsymbol\varphi^{\mathsf T}\mathsf L\boldsymbol\varphi,
 \qquad J(t)=\frac{e_*^2}{C_{\rm e}(t)},
 \label{SM:eq:RCenergy}
\end{equation}
where $e_*$ is a fixed charge scale and $\mathsf L$ has diagonal
entries $2$ and nearest-neighbor entries $-1$.
Thus the electrical energy is the chain Hamiltonian in main-text Eq.~(4).

Johnson voltage noises satisfy
$\langle\xi_i(t)\xi_j(t')\rangle=2R_{\rm e}T_\alpha
\delta_{ij}\delta(t-t')$
\cite{Nyquist1928,FreitasDelvenneEsposito2020}, with
$T_\alpha=k_{\rm B}T_\alpha^{\rm phys}$.
Kirchhoff's equation,
$R_{\rm e}e_*^2\dot\varphi_i=-\partial_{\varphi_i}H+e_*\xi_i$,
gives the Langevin dynamics following main-text Eq.~(4), with
$\Gamma=(R_{\rm e}e_*^2)^{-1}$.
The mode-variance relaxation time is therefore
\begin{equation}
 t_k=\frac{R_{\rm e}C_{\rm e}}{2a_k},
 \qquad a_k=4\sin^2\!\frac{\pi k}{2(N+1)}.
 \label{SM:eq:RCmapping}
\end{equation}
For $N=2^5$, $R_{\rm e}=10\,\mathrm{M}\Omega$, and
$C_{\rm e}=420\,\mathrm{pF}$, this gives
$t_N=0.526\,\mathrm{ms}$ and $t_1=0.232\,\mathrm{s}$,
the relaxation bounds quoted in the main text. These component
values are comparable to those in thermal-noise experiments
\cite{CilibertoImparatoNaertTanase2013}.

Equal-resistance banks at $T_h$ and $T_c$ implement the contacts.
The isolated strokes disconnect these links and change the capacitance
without transferring charge between nodes.
Voltage measurements give $e_j=C_{\rm e}V_j$. The inverse map
$\varphi_i=e_*^{-1}\sum_{j=0}^{i-1}e_j$, followed by the sine transform,
then determines the mode variances.
Differentiating $H$ at fixed charges yields
\begin{equation}
 W_{\rm on}=-\frac12\int\sum_{j=0}^N\langle V_j^2\rangle\,dC_{\rm e},
 \qquad Q_\alpha=\Delta\langle H\rangle_\alpha-W_{{\rm on},\alpha}.
 \label{SM:eq:RCworkheat}
\end{equation}
Including both contacts and isolated rescalings gives
$W_{\rm out}=-W_{\rm on}$. These expressions specify the heat,
work, and mode-variance measurements proposed in the main text.

\FloatBarrier
\bibliography{references}